\documentclass[reprint,aps,prl,floatfix,superscriptaddress,longbibliography]{revtex4-2}
\usepackage{braket}
\usepackage{graphicx}
\usepackage{amssymb,amsmath}
\usepackage{dcolumn}
\usepackage{siunitx}
\usepackage{bm}
\usepackage[T1]{fontenc}
\usepackage{xcolor}
\usepackage{cancel}
\usepackage{tikz}
\usepackage{txfonts}
\usepackage{soul,physics}
\usepackage[colorlinks=true,breaklinks=true,urlcolor=blue,linkcolor=blue,citecolor=blue]{hyperref}
\usepackage[normalem]{ulem} 

\newif\ifshowchanges
\showchangestrue                 

\ifshowchanges
  \DeclareRobustCommand{\change}[2]{%
    \texorpdfstring{%
      \if\relax\detokenize{#1}\relax
        {\color{blue}#2}%
      \else
        \ifmmode
          {\color{red}\cancel{#1}}\;{\color{blue}#2}%
        \else
          {\color{red}\st{#1}}\hspace{0.25em}{\color{blue}#2}%
        \fi
      \fi
    }{#2}%
  }
\else
  \DeclareRobustCommand{\change}[2]{#2}
\fi

\definecolor{atomR}{HTML}{104862}
\definecolor{latticeEdge}{HTML}{64748B}

\newcommand{\atomdot}[2]{%
  \ifnum#2=1
    \filldraw[fill=atomR, draw=black, line width=0.35pt]
      (#1) circle[radius=0.2];
  \else
    \filldraw[fill=white, draw=black, line width=0.35pt]
      (#1) circle[radius=0.2];
  \fi
}

\newcommand{\pairatomic}[7]{%
  \tikz[baseline=-0.5ex, scale=0.25]{%
    \begin{scope}[rotate=#1]
      \coordinate (O)  at ( 0.000, 0.000);
      \coordinate (TL) at (-0.500, 0.866);
      \coordinate (TR) at ( 0.500, 0.866);
      \coordinate (BL) at (-0.500,-0.866);
      \coordinate (BR) at ( 0.500,-0.866);

      \draw[latticeEdge, line width=0.6pt]
        (O) -- (TL) -- (TR) -- cycle;
      \draw[latticeEdge, line width=0.6pt]
        (O) -- (BL) -- (BR) -- cycle;

      \atomdot{O}{#3}
      \atomdot{TL}{#4}
      \atomdot{TR}{#5}
      \atomdot{BL}{#6}
      \atomdot{BR}{#7}
    \end{scope}

    \node[font=\scriptsize, anchor=north]
      at (0,-1.02) {$#2$};
  }%
}
\begin{document}


\title{Direct spatiotemporal observation of spinons on a Rydberg quantum simulator}

\author{Tsz-Chun Tsui$^{*,\dagger}$}

\author{Feng Chen$^{*,\dagger}$}

\author{Xiaoyu Jiang$^{*}$}
\affiliation{Jiusuan Laboratory, Quantum Science Center of Guangdong-Hong Kong-Macao Greater Bay Area, Shenzhen 518045, China}
\author{Wei Xu$^{*,\dagger}$}
\affiliation{Beijing National Laboratory for Condensed Matter Physics\\ and Institute of Physics, Chinese Academy of Sciences, Beijing 100190, China}
\affiliation{Department of Physics and Chongqing Key Laboratory for Strongly Coupled Physics, Chongqing University, Chongqing 401331, China}
\author{Yuanjiang Tang$^{*}$}
\author{Kunhong Shen}
\author{Kunlun Dai}
\author{Zhaodong Huo}
\author{Zhigao Li}
\author{Xinhui Liang}
\author{Yangyang Liu}
\author{An Luo}
\author{Yanxing Luo}
\author{Haoran Qin}
\author{Jifa Sun}
\author{Zhiyong Tan}
\author{Wenping Wang}
\author{Xiaoling Wu}
\author{Guitian You}
\author{Xingyu Zhao}
\author{Entong Zhao}
\author{Yang Zou}
\affiliation{Jiusuan Laboratory, Quantum Science Center of Guangdong-Hong Kong-Macao Greater Bay Area, Shenzhen 518045, China}

\author{Xiaobin Ma}
\affiliation{Jiusuan Laboratory, Quantum Science Center of Guangdong-Hong Kong-Macao Greater Bay Area, Shenzhen 518045, China}
\author{Bing Yang}
\affiliation{State Key Laboratory of Quantum Functional Materials,
Department of Physics and Guangdong Basic Research Center of Excellence for Quantum Science,
Southern University of Science and Technology, Shenzhen 518055, China}
\affiliation{Quantum Science Center of Guangdong-Hong Kong-Macao Greater Bay Area, Shenzhen 518045, China}
\author{Chang-Yan Wang$^{\dagger}$}
\affiliation{Department of Physics and Chongqing Key Laboratory for Strongly Coupled Physics, Chongqing University, Chongqing 401331, China}
\affiliation{Center of Quantum Materials and Devices, Chongqing University, Chongqing 401331, China}
\author{Xue-Feng Zhang}
\affiliation{Center of Quantum Materials and Devices, Chongqing University, Chongqing 401331, China}
\affiliation{Department of Physics and Chongqing Key Laboratory for Strongly Coupled Physics, Chongqing University, Chongqing 401331, China}
\author{Qi-Kun Xue}
\affiliation{Quantum Science Center of Guangdong-Hong Kong-Macao Greater Bay Area, Shenzhen 518045, China}
\affiliation{State Key Laboratory of Quantum Functional Materials, Department of Physics, 
Guangdong Basic Research Center of Excellence for Quantum Science, and College of 
Semiconductors (National Graduate College for Engineers), Southern University of 
Science and Technology, Shenzhen 518055, China}
\affiliation{Department of Physics, Tsinghua University, Beijing 100084, China}
\author{Dongyang Cao}
\affiliation{Jiusuan Laboratory, Quantum Science Center of Guangdong-Hong Kong-Macao Greater Bay Area, Shenzhen 518045, China}
%

\begin{abstract}

Fractionalization underpins quantum spin liquids and their emergent gauge fields, deconfined quantum criticality and high-temperature superconductivity~\cite{Kitaev2006Anyons, Savary2017Quantum, Senthil2004Deconfined, Anderson1987Resonating, LeeNagaosaWen2006}. Ensemble-averaged spectroscopies average over many events, whereas a shot-by-shot view exposes the single-event dynamics essential to the interactions among multiple spinons, the fractionalized carriers of spin, and their strings. Here, we create spinons with controlled gauge charges and observe their spinon--string dynamics in real space and time, on a Kagome Rydberg atom array realizing an effective (2+1)D U(1) lattice gauge theory. A single spinon propagates within a cone imposed by the directional geometry of its gauge string. When multiple spinons interact, their strings bend, branch and reconnect, revealing dynamics that are intrinsically two-dimensional. As in a cloud chamber, we resolve each single-shot outcome into a distinct event class. Oppositely charged spinons annihilate, or one collides with its partner's string and forms a three-pronged junction. A gauge constraint forbids the strings of same-charge spinons from crossing, driving correlated motion. For oppositely charged spinons, the relative weights of the encounter outcomes show no measurable dependence on cone overlap within the explored range, consistent with control by local gauge-string couplings. These observations open a microscopic window onto strongly correlated systems governed by emergent gauge fields.

\end{abstract}

\maketitle

Fractionalization, the partitioning of an elementary quantum number across many degrees of freedom, is among the most striking manifestations of long-range quantum entanglement in many-body systems~\cite{Balents2010Spin,Senthil2004Deconfined,Savary2017Quantum,Wen2017,Anderson1987Resonating}. 
In a quantum spin liquid or a lattice gauge theory (LGT), an emergent gauge charge in the bulk can be created only together with an opposite charge, and the two are joined by a string of flux. 
A spinon, the fractionalized carrier of spin, is one such charge. Its string is far more than a passive connector. It binds the motion of the spinon, stores an energy that grows with its length, and mediates the interaction between gauge charges, so that the two form a single dynamical entity. The string tension helps determine whether opposite charges are confined or deconfined~\cite{Wilson1974Confinement}, and shapes the competition between spin-liquid and conventionally ordered phases in frustrated magnets~\cite{Savary2017Quantum}. Momentum-resolved spectroscopies map continua of fractionalized excitations~\cite{Han2012Fractionalized,Mourigal2013,Breidenbach2025Universal}, but microscopic dynamics and gauge-string interactions are generally accessed indirectly through model-dependent spectral analysis. Watching the dynamics in real space and time would determine the underlying couplings~\cite{Surace2020Lattice,Cheng2024Emergent} and expose the site-resolved Gauss-law constraint that coarse graining obscures. When many spinons coexist, the motion of each is set by its coupling to its own string, to the strings of the others, and to the interactions among the strings, so that a shot-by-shot view would resolve their encounters event by event.

Quantum simulators with site-resolved control and single-shot readout make such a view possible~\cite{Martinez2016RealTime,deLeseleuc2019Observation,Yang2020Observation,Semeghini2021Probing,Satzinger2021Realizing,Mildenberger2025Confinement}. Emergent lattice gauge theories provide a framework for programmable quantum simulation~\cite{Zohar2016Quantum,Banuls2020LGT,Cheng2024Emergent,Halimeh2025ColdAtom}. In one-dimensional systems, real-time measurements have resolved spin--charge separation in electronic chains~\cite{Vijayan2020TimeResolved,Arute2021Spincharge}, as well as the propagation of isolated charges and string breaking in a trapped-ion $\mathbb{Z}_2$ LGT~\cite{De2026String}. In two dimensions, gauge charges and their connecting strings have been visualized in real space, and string breaking has been observed~\cite{Cochran2025Visualizing,GonzalezCuadra2025Observation}. Trapped-ion and superconducting experiments have recently realized two-dimensional string dynamics with explicit plaquette terms, making the gauge field itself dynamical~\cite{Joshi2026Plaquette,Stelea2026Strings}. What remains is to resolve how multiple spinons and their strings interact. In two dimensions, interacting spinons and their strings can undergo spinon--spinon encounters, spinon--string collisions and string reconnection, accessing transversely bent strings, spatial junctions and extended string networks that a strictly one-dimensional chain cannot host. $\mathrm{U}(1)$ gauge charges carry a sign, allowing like-charged and oppositely charged pairs to be compared directly, a freedom unavailable in $\mathbb{Z}_2$ with self-conjugate charges. Yet these interactions have not been resolved into individual events, whose outcomes are encoded in the charge and string configurations recorded by single snapshots.

Here we address this challenge using an effective $\mathrm{U}(1)$ LGT on a Kagome Rydberg atom array~\cite{Surace2020Lattice,Celi2020Emerging}. Boundary engineering prepares individual spinons with selected gauge-charge signs~\cite{Xu2026Interplay}, allowing us to compare like-charged and oppositely charged pairs and classify their interacting spinon--string configurations shot by shot. Counterintuitively, removing one edge site creates an individual spinon because the edge acts as a reservoir of compensating gauge charge, conserving the total charge of the system and its boundary. We track each spinon with its string, whose geometry confines it to a propagation cone, and reproduce its dynamics quantitatively by simulation, validating the platform. For multiple excitations, a cloud-chamber-like analysis resolves their encounters into distinct single-shot events. Oppositely charged spinons annihilate and reconnect their strings, collide with a partner's string without annihilating, or have their strings merged by virtual pairs from the vacuum~\cite{Xu2026Interplay}. The relative event proportions show no measurable dependence on cone overlap within the explored range, although the overall encounter rate changes. This separation is consistent with geometry controlling the encounter rate and local gauge-string dynamics influencing the outcome. For like-charged spinons, the directed strings cannot cross under the local Gauss-law constraint, which redirects their propagation channels and correlates their dynamics. Together, these observations establish Rydberg atom arrays as a platform where spinons and their confining strings can be created in controlled numbers, resolved together in real space and time, and made to interact, opening a microscopic window onto emergent gauge theories in (2+1) dimensions.

\begin{figure*}[t]
\centering
\includegraphics[width=\textwidth]{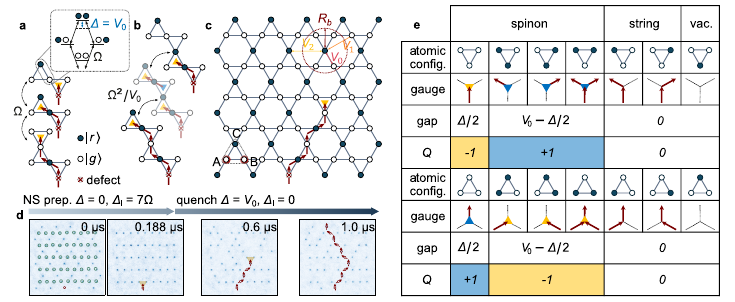}
\caption{\label{fig_introduction} \textbf{Spinon dynamics and string growth in a (2+1)D Rydberg atom array.}
\textbf{a}, At $\Delta=V_0$, the Rabi term $\sigma_l^x$ resonantly couples the degenerate bond configurations $\ket{gr}$, $\ket{rg}$ and $\ket{rr}$ (inset). In the nematic-state (NS) background, only the atoms belonging to a spinon (yellow triangles) have exactly one $\ket{r}$ neighbour and can therefore flip, which moves the spinon by one site and drives both the spinon dynamics and the growth of the string.
\textbf{b}, Off-resonant Rabi coupling instead creates and annihilates virtual spinon--antispinon pairs, allowing the spinon to hop to next-nearest-neighbour sites. 
This higher-order process has an effective strength $\propto\Omega^2/V_0$.
\textbf{c}, Neutral atoms in optical tweezers are arranged into a Kagome array of three sublattices A, B and C, with lattice spacing $a=\SI{6.7}{\micro\meter}$ and Rydberg blockade radius $R_\mathrm{b}\approx1.2a$. An addressing beam acting on the A and B sublattices provides the local light shift $\Delta_l$. 
A defect in the first row creates a spinon, whose current position is marked by a dark-yellow triangle, while the red arrows trace the connecting string as it grows. 
The string length is limited by its tension energy, which is proportional to $V_1-V_2$ and grows linearly with length.
\textbf{d}, NS preparation and quench. An NS is prepared by applying the local light shift $\Delta_l=7\Omega$ and the global resonance condition $\Delta=0$. The system is then quenched to the facilitation condition $\Delta=V_0$ and the addressing beam is switched off. Experimental snapshots capture the system in the initial polarized state (\SI{0}{\micro\second}), the prepared NS state (\SI{0.188}{\micro\second}), and after evolving for \SI{0.6}{\micro\second} and \SI{1.0}{\micro\second}. Dark spots correspond to atoms detected in the $\ket{g}$ state, and the triangular markers and red arrows denote spinons and strings, respectively. Green circles mark the sites where the local light shift $\Delta_l$ is applied.
\textbf{e}, Overview of the atomic configurations, gauge representations, gaps and charges $Q$ of the spinon, its antiparticle, the string and the vacuum.} 
\end{figure*}

 Our experiments use $^{87}$Rb atoms trapped in an optical tweezer array generated by a spatial light modulator. The array comprises a triangular lattice with spacing $a=\SI{6.7}{\micro\meter}$ hosting the central target region, together with two rectangular reservoirs above and below, for a total of 332 tweezers. After stochastic loading from a magneto-optical trap, the atoms are rearranged into defect-free configurations [see the Supplementary Information (SI) for details]. The target region realizes a Kagome lattice of $N=75$ atoms embedded in the triangular array, spanning $L_x\times L_y =5\times6$ unit cells, with the sites at the array boundary truncated (Fig.~\ref{fig_introduction}\textbf{c}). The atoms are then cooled to \SI{1}{\micro\kelvin} and optically pumped into the state $\ket{g}=\ket{5S_{1/2},F=2,m_F=2}$, so that each experimental run starts from the product state $\ket{g}^{\otimes N}$.

 The atomic ground state $\ket{g}$ is coupled to the Rydberg state $\ket{r}=\ket{68S_{1/2},m_J=1/2}$ through a two-photon transition, with the intermediate state $\ket{e}=\ket{6P_{3/2},F=3,m_F=3}$ far detuned and effectively unpopulated (Extended Data Fig.~\ref{fig_apparatus}\textbf{b}). Across the target region, we obtain a homogeneous Rabi frequency $\Omega=2\pi\times\SI{2.5}{\mega\hertz}$, with a $1/e$ decay time of \SI{12.5}{\micro\second} for the Rabi oscillations and a Ramsey coherence time $T_2^*=\SI{9.4}{\micro\second}$ (see SI). The dynamics is governed by the Ising-like Hamiltonian~\cite{Browaeys2020ManyBody,Bernien2017Probing} ($\hbar=1$ hereafter),
\begin{align}
H = \frac{\Omega}{2} \sum_l  \sigma_l^x -\sum_l (\Delta+\Delta_l) n_l + \sum_{l<l'} V_{l,l'} n_l n_{l'}, \label{hamiltonian}
\end{align}
where $n_l=\ket{r_l}\!\bra{r_l}$ projects onto the Rydberg state of atom $l$, and $\sigma_l^x$ $=\ket{g_l}\!\bra{r_l}+\ket{r_l}\!\bra{g_l}$ flips the atom between $\ket{g}$ and $\ket{r}$. The global (local) detuning $\Delta$ ($\Delta_l$) is set by the Rydberg (addressing) lasers, and the interactions follow the van der Waals form $V_{l,l'}=C_6/|\textbf{r}|_{l,l'}^6$, with their strength tuned through the lattice constant $a$. For our choice of $a$, the nearest-neighbour interaction is $V_0=2\pi\times\SI{6.5}{\mega\hertz}$ (see SI), corresponding to a blockade radius $R_b=(C_6/\Omega)^{1/6}\approx1.2a$.


The dominant contributions of the potential term in the Hamiltonian are the nearest-neighbour repulsion $V_0$ and the global detuning $\Delta$, with the local detuning set to $\Delta_l=0$. Writing $N_x$ for the number of Rydberg excitations on triangle $x$, with the triangle centres forming the dual honeycomb lattice, the potential energy is minimized at the facilitation point $\Delta=V_0$. At this condition, an existing Rydberg excitation shifts the transition of a neighbouring atom into resonance (Inset of Fig.~\ref{fig_introduction}\textbf{a}), and a broad range of many-body dynamical phenomena has been observed in this regime~\cite{Marcuzzi2017Facilitation, Osterholz2025Collective}. The resulting ``triangle rule'', analogous to the ice rule, requires $N_x=1$ on every triangle and implies a macroscopic degeneracy with the associated Pauling residual entropy~\cite{Pauling1935Structure}. In our geometry, the boundary shape and the long-range interactions lift this degeneracy in favour of the nematic state (NS)~\cite{Samajdar2021Quantum, Yan2023spinglass, GonzalezCuadra2025Observation, Xu2026Interplay}. We prepare the NS by applying a local detuning $\Delta_l=7\Omega$ on sublattices A and B with the addressing tweezer array, followed by a global $\pi$-pulse that excites the atoms on sublattice C to the Rydberg state (Fig.~\ref{fig_introduction}\textbf{d}).


\begin{figure*}[t]
\includegraphics[width=0.95\textwidth]{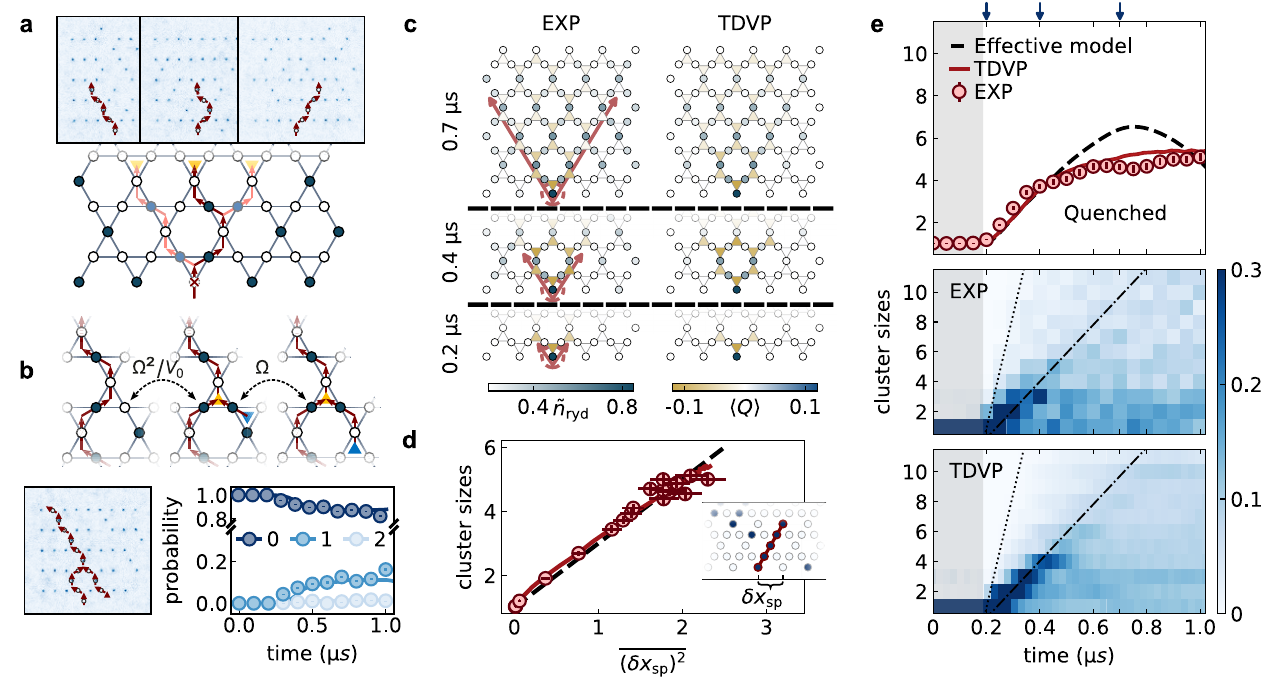}
\centering
\caption{\label{fig_singlecharge} \textbf{Dynamics of an individual spinon.}
\textbf{a}, Schematic diagram of the spinon's propagation, confined by the resonant dynamics to a propagation cone (bounded by light-red arrows). Top, experimental snapshots with spinons propagating along different directions within the cone.
\textbf{b}, Schematic diagram of the spinon's branching. A spinon--antispinon pair created beside the string through a second-order process grows a branch, which is then extended by resonant propagation. Bottom left, an experimental snapshot of a branched string. 
Bottom right, the time evolution of the probabilities of observing 0 (dark blue), 1 (blue) and 2 (light blue) branches, with the markers (lines) showing the
experimental (TDVP) results.
\textbf{c}, The left (right) column shows the experimental (TDVP) spatial maps of the Rydberg population $\tilde n_\mathrm{ryd}$ after background subtraction (marked by circles) and of the charge density $\langle Q\rangle$ at the end of the string (marked by triangles) at $t=$0.2, 0.4 and \SI{0.7}{\micro\second} (from bottom to top), the times of which are marked by arrows in \textbf{e}. 
The strings and charges are obtained by averaging over single-shot snapshots, each cluster being rooted at the fixed initial defect (red dashed circle). The red arrows denote the propagation cone, within which the Rydberg excitations and the charges are mainly confined.
\textbf{d}, The cluster size, $L$, is plotted against the mean squared displacement $\overline{(\delta x_\mathrm{sp})^2}$, with $L$ counted in lattice sites and $\delta x_\mathrm{sp}$ in dimensionless lattice-step units (see SI), for the experiment (red circles), the TDVP (solid red line) and the effective model (black dashed line). The experimental points span all evolution times in \textbf{e}. Inset, definition of $\delta x_\mathrm{sp}$, the net transverse displacement measured in lattice steps, for a cluster of size $L=5$ taken from an experimental snapshot. The cluster spans four bonds, so its path length is $(L-1)a=4a$.
\textbf{e}, The upper panel shows the mean cluster size versus time for the experiment, TDVP and effective model, with the NS preparation shaded in grey and the post-quench stage labelled ``Quenched''. 
The middle (bottom) panel shows the experimental (numerical) cluster-size distribution. The dotted (dash-dotted) line denotes the propagation speed set by many-body scars (effective model). For \textbf{b}-\textbf{e}, markers and distributions are data from 1000 experimental shots.}
\end{figure*}

 Rewriting the potential term as $H_0=V_0/2\sum_{x}(N_{x}-1)^2$ up to an additive constant shows that particle ($N_{x}=2$) and hole ($N_{x}=0$) excitations on a triangle carry the same gap energy $V_0/2$. There are thus four types of spinon excitations, distinguished by the triangle orientation (up or down) and the excitation number (zero or two). In the language of the LGT~\cite{Moessner2001ShortRanged,GonzalezCuadra2025Observation}, they carry gauge charges $Q_{x}=\eta_x(N_{x}-1)$, with $\eta_x=-1$ ($+1$) for up (down) triangles. The triangle rule defines the charge-free vacuum, and the dynamics studied here additionally explores the sectors with $N_x=0$ and $N_x=2$, which carry $|Q_x|=1$. Neglecting the high-energy fully occupied state with $|Q_{x}|=2$, we label the spinons by bosonic fields $\psi_{x}$ and $\bar\psi_{x}$ of positive and negative charge, respectively, where $x$ runs over the triangle centres of the dual honeycomb lattice. The gauge charge then reads $Q_{x}=\psi_{x}^\dagger\psi_{x}-\bar\psi_{x}^\dagger\bar\psi_{x}$, subject to the hard-core constraint $\psi_{x}^\dagger\psi_{x}+\bar\psi_{x}^\dagger\bar\psi_{x}\leq1$.

 The spinon dynamics is driven by the Rabi term. Within the NS vacuum, a single atomic flip creates a spinon--antispinon pair on adjacent dual sites at an energy cost $V_0$, as depicted in Fig.~\ref{fig_introduction}\textbf{b}. The same term also moves an existing spinon or antispinon between nearest-neighbour dual sites. Both processes conserve the total gauge charge. These processes are captured by the LGT Hamiltonian~\cite{zhang18,GonzalezCuadra2025Observation},
\begin{align}
    \label{h_lgt}
    H_{\rm LGT} &= \frac{\Omega}{2} \sum_{\langle x, x' \rangle} \Big[ \psi_{x}^{\dagger}S^{+}_{\langle x, x'\rangle}\bar\psi_{x'}^{\dagger} + \bar\psi_{x}S^{+}_{\langle x, x'\rangle}\psi_{x'} + \psi_{x}^{\dagger}S^{+}_{\langle x, x'\rangle}\psi_{x'}   \nonumber \\
    &+ \bar\psi_{x}S^{+}_{\langle x, x'\rangle}\bar\psi_{x'}^{\dagger}+ {\rm h.c.} \Big]+ \frac{V_0}{2}\sum_{x}Q_{x}^2+H_{\mathrm{G}},
\end{align}
where the spinons couple to a U(1) gauge field represented by spin-$1/2$ operators $S_l^z$ on each link $l$ (see SI), and $H_{\mathrm{G}}$ retains the Rydberg interactions beyond nearest neighbours, which set the string tension discussed below.

A spinon and its antiparticle, created together from the vacuum, remain connected by a single gauge-flux line (Fig.~\ref{fig_introduction}\textbf{e}). In contrast to the spreading flux of QED, this line behaves like the gluon flux string of QCD~\cite{Wilson1974Confinement}. As a one-dimensional topological defect, the string carries a tension energy. A moving spinon therefore stretches or shortens its attached string, and sufficient stretching, or a quench of the tension, causes string breaking~\cite{Hebenstreit2013StringBreaking, Banerjee2012Atomic, GonzalezCuadra2025Observation}. The string tension, set by the Rydberg interactions beyond nearest neighbours, is $v\approx V(\sqrt{3}a)-V(2a)\approx0.02\,V_0$ for our parameters, so the spinon propagates essentially freely until the accumulated tension energy becomes comparable to $\Omega$. Certain spinons can also attach three field lines at no additional energy cost, acting as junctions that connect strings~\cite{Xu2026Interplay}, as indicated by the three-pronged configurations in Fig.~\ref{fig_introduction}\textbf{e}. By hosting such a junction, a spinon can engage a string other than its own on contact, the process underlying the spinon--string collisions we examine below. 
We verify that the observed dynamics is consistent with the LGT gauge constraints summarized in the table in Fig.~\ref{fig_introduction}\textbf{e}, as evidenced by the negligible occurrence of three Rydberg excitations in a triangle (see Methods for the constraint analysis and the SI for further details of the LGT mapping).

\begin{figure*}[t]
\includegraphics[width=0.95\textwidth]{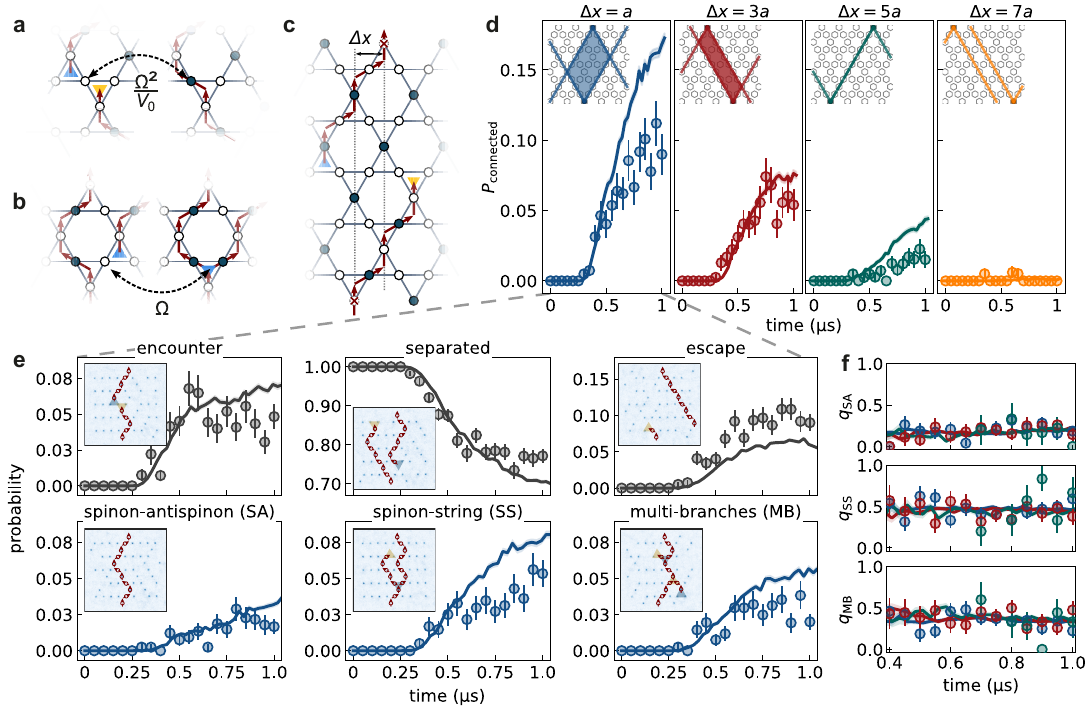}
\centering
\caption{\label{fig_twocharge_opposite_sides} \textbf{Spatiotemporal observation of strings' connection.}
\textbf{a}, Annihilation of a spinon--antispinon pair, followed by the merging of their strings into one. 
\textbf{b}, Spinon--string collision, in which a mobile spinon collides with a string and forms a three-pronged junction. 
These processes have characteristic strengths proportional to $\Omega^2/V_0$ and $\Omega$, respectively.
\textbf{c}, Schematic diagram of a spinon (bottom, yellow triangle) and its antispinon (top, blue triangle), prepared on opposite sides of the array and each connected by its own string to the bottom (top) boundary defect. 
The horizontal separation between the two boundary defects defines $\Delta x$.
\textbf{d}, The probability of connection $P_\mathrm{connected}$, defined as the fraction of shots in which the bottom and top defects are connected within a cluster, is plotted against the evolution time $t$ for initial separations $\Delta x=a$ (blue), $3a$ (red), $5a$ (green) and $7a$ (orange).
Insets show the initial positions of the spinon and antispinon and the boundaries of their respective propagation cones, with the shaded regions marking the overlap of the two cones. 
The overlap area decreases across the insets as $\Delta x$ increases and vanishes for $\Delta x=7a$.
\textbf{e}, Probabilities of six event classes at $\Delta x=a$ as a function of evolution time.
Each panel shows the statistics for one of the six event classes: encounter, separated, escape, spinon--antispinon (SA), spinon--string (SS) and multi-branch (MB).
The inset of each panel shows a representative snapshot of that event.
\textbf{f}, Time-resolved fractions of connected events $q_i$ for SA, SS and MB at $\Delta x=a$ (blue), $3a$ (red) and $5a$ (green).
For \textbf{d}-\textbf{f}, solid lines denote the TDVP simulations and all markers are experimental data from 1000 shots.
}
\end{figure*}

 We now investigate the spatiotemporal dynamics of a single spinon experimentally. During atom rearrangement, we deliberately leave one edge site unoccupied (Fig.~\ref{fig_introduction}\textbf{c}). Removing this edge atom prevents the adjacent triangles from reaching the NS condition $N_x=1$. The modified boundary retains the compensating charge, while the bulk triangle hosts one mobile spinon whose sign is fixed by its orientation. After the NS is prepared at \SI{0.188}{\micro\second} (Fig.~\ref{fig_introduction}\textbf{d}), the addressing laser is switched off and the detuning is quenched to the facilitation condition $\Delta=V_0$, turning the NS into the vacuum background in which the spinon propagates. To extract the string from the measured snapshots, we introduce the background-subtracted population $\tilde{n}_{\rm ryd}$ by transforming the population on sublattice C, $n_{i\in C}\to1-n_{i\in C}$, which maps the NS itself to zero background-subtracted population, $n_{\rm ryd}=0$. Then, a tree-search algorithm identifies the cluster rooted at the initial spinon position. As shown in Fig.~\ref{fig_singlecharge}\textbf{a}, the spinon injected by the bottom-edge defect carries a negative gauge charge (yellow triangle), which is conserved throughout the dynamics. The evolution generates a coherent superposition of all allowed propagation paths, and each snapshot, as a projective measurement, captures one such configuration, with the gauge string connecting the spinon to the edge defect (Fig.~\ref{fig_singlecharge}\textbf{a}, top).


Beyond a single main path, the string develops branches at long evolution times, as shown in the snapshot of Fig.~\ref{fig_singlecharge}\textbf{b} (bottom left). The spinon sitting at the junction that binds three strings, predicted theoretically~\cite{Xu2026Interplay}, is thereby observed directly in the experiment. A branch can form, for example, when an off-resonant spinon--antispinon pair is created next to the string and the antispinon propagates away resonantly (Fig.~\ref{fig_singlecharge}\textbf{b}, top). The measured probabilities of clusters carrying zero, one or two branches (Fig.~\ref{fig_singlecharge}\textbf{b}, bottom right) show that branched clusters remain a minority channel, accounting for about \SI{15}{\percent} of the snapshots at $t=\SI{1}{\micro\second}$, consistent with the branching process being second-order in $\Omega^2/V_0$. For the quantitative analysis below, we therefore use the main path as the observable proxy for the string and take its length $L$, counted in lattice sites, as a faithful measure of the cluster size. The spinon starts as a point-like excitation on the edge ($L=1$, root only, no bond), and $L=2$ corresponds to the first string segment of length $a=\SI{6.7}{\micro\meter}$. The physical path length is therefore $(L-1)a$, so one unit increase in $L$ adds exactly one bond of the Kagome lattice. We exclude this additional spinon--antispinon background by restricting the analysis to the cluster rooted at the defect, so that only the spinon of interest is tracked (see Methods).

 Due to the geometric constraint of the string, the spinon--string cluster can grow only within a cone-shaped region, which we refer to as the propagation cone. The constraint is directly visible at $t=0.2$, $0.4$ and $\SI{0.7}{\micro\second}$ in the background-subtracted population $\tilde{n}_{\rm ryd}$ (Fig.~\ref{fig_singlecharge}\textbf{c}), which remains concentrated inside the cone throughout the evolution. The gauge-charge density $\langle Q\rangle$ likewise shows pronounced negative values inside the cone, confirming that the motion of the injected $Q=-1$ spinon is governed by its attached string. Both the spatial confinement and the charge distribution are quantitatively reproduced by two-dimensional time-dependent variational principle (TDVP) simulations~\cite{Haegeman2011TDVP,Ho2019PeriodicOrbits} of the Rydberg Hamiltonian, Eq.~\eqref{hamiltonian}, explicitly including the positional disorder of the atoms.

During propagation, the injected spinon also spreads in the transverse $x$ direction, quantified by the variance $\overline{(\delta x_{\mathrm{sp}})^2}$ of its displacement $\delta x_{\mathrm{sp}}$ from the edge defect. The experimental data show a clear linear relation between the cluster size and this variance (Fig.~\ref{fig_singlecharge}\textbf{d}). Two transverse directions are available only when extending the string from odd $L$. The intervening extension is forced. Assigning equal weight to the two directions whenever they are available gives a binomial displacement distribution over the allowed paths, yielding $\overline{(\delta x_{\mathrm{sp}})^2}\approx(\overline{L}-1)/2$, with $L$ counted in lattice sites and $\delta x_\mathrm{sp}$ in dimensionless lattice-step units. The same assumption yields an effective model in which the spinon hops between adjacent rows with alternating amplitudes $\Omega/2$ and $\sqrt{2}\Omega/2$, while the growing string adds a potential that rises linearly with the row index. The two amplitudes correspond to the cases in which only one, or both, of the two transverse directions are available. In the latter case, the left-right symmetry renders the two directions degenerate and phase-coherent, thereby enhancing the amplitude by $\sqrt{2}$ (see SI for detailed discussion). The propagation is dominated by resonant hopping, with the second-order processes retained in the full effective model having only a minor effect on the scale of Fig.~\ref{fig_singlecharge}.

At early times $t\lesssim\SI{0.4}{\micro\second}$, the mean cluster size grows linearly in both experiment and simulation (Fig.~\ref{fig_singlecharge}\textbf{e}). In this regime, the string is short and its tension negligible, so the effective model reduces to free hopping and the spinon moves ballistically. Once the string has grown long enough for the tension to be significant, the same model describes a generalized Wannier--Stark problem (see SI). In the ideal case, this mapping predicts an oscillation of the cluster size. Experimentally, however, the positional disorder of the atoms imprints a distribution on the Rydberg interaction strengths (see Methods)~\cite{Marcuzzi2017Facilitation}, so that different spinon paths acquire slightly different phases and no longer add coherently. The oscillation is thereby damped, and the mean cluster size $\overline{L}$ saturates to a plateau. This behaviour is captured by the TDVP simulations, which include the full lattice geometry and positional disorder, and the measured and simulated evolutions of the cluster size distribution agree quantitatively over the entire evolution window, as shown in the middle and bottom panels of Fig.~\ref{fig_singlecharge}\textbf{e}. The dotted and dash-dotted lines represent the propagation speed set by many-body scar dynamics and effective model, respectively (see SI for details).

With the single-spinon dynamics quantitatively calibrated, we now build on this baseline and turn to the multi-spinon regime, in which interactions between the spinons and their attached strings give rise to a richer set of dynamical processes than single-spinon propagation. We bring multiple spinons into play, beginning with a spinon and an antispinon created at defects on opposite edges and steered toward one another (Fig.~\ref{fig_twocharge_opposite_sides}\textbf{c}). To characterize the dynamics of this two-spinon configuration, we analyse the background-subtracted cluster distribution in every shot. These shots record when and how the two spinons meet and interact, resolving each encounter into a distinct event class (Fig.~\ref{fig_twocharge_opposite_sides}\textbf{e}). As a measurable proxy for this interaction, we extract the fraction of shots in which both boundary defects belong to a single connected cluster, defining the string-connection probability $P_{\mathrm{connected}}$.

For $\Delta x=a$, $P_{\mathrm{connected}}$ increases with evolution time and reaches approximately \SI{10}{\percent} by $t=\SI{1.0}{\micro\second}$. 
To probe the dependence of $P_{\mathrm{connected}}$ on propagation-cone overlap, we vary $\Delta x$ between the two boundary defects (Fig.~\ref{fig_twocharge_opposite_sides}\textbf{d}). 
$P_{\mathrm{connected}}$ decreases as the overlap area of the two propagation cones shrinks. At $\Delta x=7a$, where the cones no longer overlap, no cluster connecting the two boundary defects is observed experimentally.
The string-connection probabilities above establish how often the two defects are linked as a function of time and $\Delta x$, but they average over all connected configurations and therefore do not reveal which string-network topology underlies a given event. The single-shot snapshots provide this information. Each projective measurement records one spinon--string configuration from the many-body state, analogous to a cloud-chamber photograph. We classify each reconstructed configuration into six mutually exclusive event classes according to the spatial arrangement of the spinons and the connectivity of their strings (Fig.~\ref{fig_twocharge_opposite_sides}\textbf{e}). Detailed definitions and assignment criteria are provided in the SI.

The first two classes, encounter and spinon--antispinon (SA) annihilation, describe the approach and the outcome of an oppositely charged spinon pair. In the encounter class, the spinon and antispinon propagate toward one another before any interaction has taken place. This event is a precursor of a potential interaction, in which the propagating spinon may subsequently annihilate, collide, or merge with the string of its antispinon. In the SA annihilation class, the spinon and antispinon annihilate on contact through second-order dynamics of strength proportional to $\Omega^2/V_0$. The string segments trailing the two charges fuse into a single line spanning the entire array, leaving a trace that records the annihilation.

Spinons do not always meet their antispinons head-on. Events in which the two charges remain apart, with their strings never touching, whether they are still converging or have already passed each other, are classified as the separated class. In the spinon--string (SS) collision class, by contrast, a spinon runs into the string trailing its antispinon. Because a spinon can host three flux lines at no energy cost (see Fig.~\ref{fig_introduction}\textbf{e}), it takes the incoming string onto itself rather than being annihilated, and the two strings rewire into a single three-pronged junction through a resonant process of strength proportional to $\Omega$ (see Fig.~\ref{fig_twocharge_opposite_sides}\textbf{b}). The charge survives the collision, and it is the topology of the string, not the charge, that is reshaped. The interaction thus leaves the gauge charge unchanged while transforming the string network, in contrast to annihilation, which neutralizes the charges.

Not all spinons interact before reaching the array edge. Some propagate to the boundary without ever meeting their partner or its string. In the escape class, one or both spinons reach an open boundary other than the edge at which they were created and exit the array. When a single spinon exits, it leaves its string stretched across the lattice as an extended trace while the remaining spinon stays inside. The apparent loss of charge at the boundary is a boundary effect rather than a violation of charge conservation, since each spinon exits carrying its own flux.

The multi-branch (MB) class collects events in which the number of spinons grows beyond the initial pair, so that the string network gains additional branches. These extra spinons, produced by off-resonant pair creation, either connect the strings of the two original spinons by drawing in a virtual pair, or branch a single string that has already reconnected after annihilation. Higher-order or multiple-scattering processes can further shape the final branching pattern. 

Fig.~\ref{fig_twocharge_opposite_sides}\textbf{e} shows the temporal evolution of the six event classes at $\Delta x=a$. Time traces for the other separations and TDVP simulations are provided in the SI. By construction, every connected configuration is assigned to exactly one of SA, SS and MB using the junction and residual-endpoint criteria specified in Extended Data Table~\ref{tab:event_classification}. The three classes therefore partition $P_{\mathrm{connected}}$, so that $P_{\mathrm{connected}}=P_{\mathrm{SA}}+P_{\mathrm{SS}}+P_{\mathrm{MB}}$. We define the conditional weights $q_i=P_i/P_{\mathrm{connected}}$, where $P_i$ denotes the probability of class $i\in\{\mathrm{SA},\mathrm{SS},\mathrm{MB}\}$. This factorized composition holds a sharper message. The channel weights are insensitive to the cone overlap. Within experimental uncertainty, $q_i$ remains approximately constant across the probed delays and for $\Delta x=a,3a$ and $5a$, with SA, SS and MB contributing about $\SI{20}{\percent}$, $\SI{47}{\percent}$ and $\SI{33}{\percent}$, respectively (Fig.~\ref{fig_twocharge_opposite_sides}\textbf{f}). 
This approximately factorized composition is consistent with geometry controlling the total connection probability through the cone overlap, while local gauge-string matrix elements set the terminal partition. We therefore regard $\{q_i\}$ as a set of effective channel weights at the present couplings, which separate the outcome of an encounter from the geometry that sets its rate.

\begin{figure}[t]
\centering
\includegraphics[width=\columnwidth]{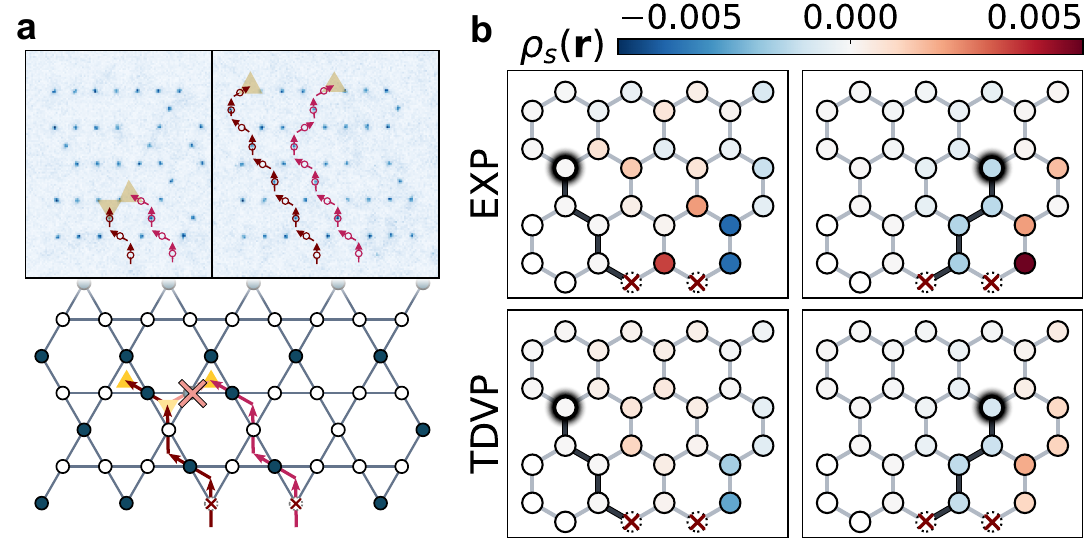}
\caption{\label{fig_twocharge} 
\textbf{Observation of spinons' correlated motion.}
\textbf{a}, Repulsion between two spinons of the same charge prepared on the same edge of the array. Bottom, schematic of the two spinons (triangles) and their attached strings (red and pink arrows); the cross marks where the two strings would meet. Such a crossing would require three Rydberg excitations on a single triangle, forming a $|Q|=2$ configuration outside the low-energy sector $|Q|\le1$, so the strings cannot pass through each other and the two spinons effectively repel. Top, experimental snapshots of the pair at an early (\SI{0.4}{\micro\second}) and a later (\SI{0.85}{\micro\second}) evolution time.
\textbf{b}, Spatial maps of the connected spinon--spinon correlation $\rho_s(\mathbf{r})$, averaged over the post-quench evolution times, for the experiment (top row) and the TDVP simulations (bottom row); each circle denotes a spinon site, and the dotted circles mark the two edge defects. The two columns correspond to the reference spinon, injected from the left defect, reaching the leftmost and rightmost edges of its propagation cone, respectively. In each map, the black-haloed circle marks the reference spinon's final position and the black solid bonds its string. The experimental data comprise 17 evolution times, with 500 consecutive shots at each time.}
\end{figure}


The configurations described above involved a spinon--antispinon pair, in which opposite charges can neutralize and their strings can merge or interact.
A pair of like charges forms a different regime. The two spinons cannot annihilate, and their strings are forbidden from crossing, for a crossing would place three Rydberg excitations on a single triangle, forming a doubly charged $|Q|=2$ configuration outside the low-energy sector $|Q|\le1$ that we study. We term this restriction the non-crossing condition, which is the microscopic statement of the Gauss law of the underlying U(1) LGT (see Methods). Unable to pass through each other, the two spinons are forced into correlated motion. To investigate it, we leave two adjacent edge sites on the same side of the array unoccupied during atom rearrangement, preparing two individual spinons of the same charge at neighbouring sites.

 As illustrated in Fig.~\ref{fig_twocharge}\textbf{a}, when the two adjacent spinons move side by side in the same direction, say both leftwards, the non-crossing condition closes the rightward string-extension channel of the left spinon, since a string growing in that direction would cross the right spinon's string. The left spinon thus keeps only a single string-extension channel, with amplitude $\Omega/2$, whereas the unconstrained right spinon retains two channels and the $\sqrt{2}\,\Omega/2$ amplitude. Moving more slowly, the left spinon remains locked to its direction until the right spinon switches direction, which releases the constraint. The two spinons then separate and propagate independently again. To quantify this correlated motion, we define the connected spatial correlation of the two spinon densities, averaged over the post-quench evolution,
\begin{equation}
\rho_s(\mathbf{r}) = \int_{t_0}^{t_{\rm end}}\!\mathrm{d}t\,\big[\langle Q_1(\mathbf{r}_{\rm f}, t)\,Q_2(\mathbf{r}, t)\rangle - \langle Q_1(\mathbf{r}_{\rm f}, t)\rangle\,\langle Q_2(\mathbf{r}, t)\rangle\big],
\end{equation}
where $Q_1(\mathbf{r},t)$ and $Q_2(\mathbf{r},t)$ denote the local densities of the spinons originating from the left and right defects, respectively, and $\mathbf{r}_{\rm f}$ is the final position of the left spinon (black-haloed circles in Fig.~\ref{fig_twocharge}\textbf{b}).

We measure $\rho_s(\mathbf{r})$ separately for the two cases in which the reference spinon propagates leftwards or rightwards (Fig.~\ref{fig_twocharge}\textbf{b}). 
Events in which the two clusters merge into a single cluster, about \SI{10}{\percent} of the shots, are excluded, so that the two spinons and their strings remain distinguishable in every retained shot. Such merging is mediated by the spinon--string interaction discussed above.
The leftward and rightward cases exhibit the same two features. First, the correlation is enhanced on the side toward which the reference spinon moves and suppressed on the opposite side: the partner preferentially follows the reference spinon's direction, both leftwards (left panels) and both rightwards (right panels). Second, where the reference string crosses the partner's propagation cone (right panels), the correlation is depleted at the sites immediately adjacent to the string, showing that the two worldlines avoid each other. These are respectively the locking and repulsion signatures of the non-crossing condition: created on neighbouring sites with offset propagation cones, the pair is biased toward a shared direction while never interpenetrating. The experimental maps are well reproduced by the TDVP simulations (bottom panels), which display the same sign structure of the correlation.


In this work, we have directly observed the real-space quantum dynamics of individual spinons and their gauge-string mediators in a programmable Rydberg atom array. By tailoring a single edge defect, we prepared an individual spinon and resolved, together with its string, its propagation within a geometry-imposed propagation cone. We then turned to multiple spinons, where the two-dimensional geometry becomes essential, as the strings gain transverse freedom and bend and branch into junctions that mediate the interactions between gauge charges. When two oppositely charged spinons meet, single-shot readout resolves their encounter into discrete events, in which the charges either annihilate and reconnect their strings, collide with a partner's string to reshape its topology, or have their strings merged by a virtual pair drawn from the vacuum. The strings of same-charge spinons, which cannot cross, instead force the charges into correlated motion. The separation of the edge defects tunes how often these encounters occur, offering a control knob over the emergent interactions. The relative weights of these channels remain unchanged within our statistical resolution for the separations and evolution time studied. Geometry thus governs whether and how often spinons interact, whereas the local gauge-string couplings govern which interaction then takes place.

These results establish Rydberg atom arrays as a versatile platform for studying fractional excitations and probing quantum-string dynamics. The event-by-event access demonstrated here, together with a tuning knob over the number, charge, and interactions of the spinons, can now be aimed at questions this experiment does not yet address. Larger systems and longer evolution times would become accessible by improving the spatial homogeneity of the interactions and suppressing atomic motion in a blue-detuned dark trap~\cite{Chew2024UltraPrecise,Barredo2020ThreeDimensional}. With longer coherence times, the dynamics would then reach the Bloch-oscillation regime of the string-tension potential~\cite{Magoni2021blochoscillations} and reveal the impact of the emergent magnetic field on the spinon dynamics~\cite{Senthil2000Z2}. Preparing more spinons, accessible within the present platform, would open a direct route toward deconfinement. A second, independent route would come from tuning the string tension, which Rydberg dressing can modify by adjusting the rigidity of the gauge string, and from reducing it toward zero, which may dissolve the confinement-induced locking and, if realized, probe the crossover toward deconfined dynamics. Site-resolved light shifts could tune this tension locally, patterning the probability of vacuum fluctuations in space. Along either route, the shot-by-shot readout would follow how the strings stretch, break, and release the charges they bind as the confinement dissolves~\cite{Senthil2004Deconfined}.

Beyond two dimensions, the edge-tailoring protocol is not restricted to the Kagome lattice and extends to other frustrated geometries, such as quantum spin ice, where spinons and their strings realize an effective (3+1)D QED~\cite{Wan2016Spinon,Pore2024}. Moving the spinons there reshapes their attached strings, which could in principle enable the control and, ultimately, braiding of string configurations. Since spinons and their gauge fields lie at the heart of quantum spin liquids and deconfined quantum criticality, such simulations would connect the microscopic dynamics observed here to those states, deepening our understanding of strongly correlated quantum systems.

\begin{acknowledgments}
We thank L.-N. Wu and F. Yang for helpful discussions.
This work is supported by the Science, Technology and Innovation Bureau of Shenzhen Municipality (Grant No. SM2400001).
X.-F. Zhang acknowledges funding from the National Natural Science Foundation of China under Grants  No.12274046, No.12674612, No.T2650101, and No.12547101, and Fundamental Research Funds for the Central Universities Grant No. 2026CDJZKPT-10. B. Yang acknowledges the National Key R\&D Program of China (Grant No. 2022YFA1405800), Shenzhen Science and Technology Program (Grant No. KQTD20240729102026004), Guangdong Major Project of  Basic and Applied Basic Research (Grant No. 2023B0303000011) and Guangdong Provincial Quantum Science Strategic Initiative (Grant No. GDZX2304006, Grant No. GDZX2405006).

\textbf{Author contributions.} T.-C.T., F.C., X.-Y.J., W.X. and Y.-J.T. contributed equally to this work. T.-C.T., F.C., X.-Y.J., W.X., B.Y., C.-Y.W. and X.-F.Z. conceived the project. T.-C.T., F.C. and X.-Y.J. developed the experimental methodology, and W.X., C.-Y.W. and X.-F.Z. formulated the theoretical framework. F.C. and W.X. performed the numerical simulations. T.-C.T., X.-Y.J., Y.-J.T., K.-H.S., K.-L.D., Z.-D.H., Z.-G.L., X.-H.L., Y.-Y.L., A.L., Y.-X.L., H.-R.Q., J.-F.S., Z.-Y.T., W.-P.W., X.-L.W., G.-T.Y., X.-Y.Z., E.-T.Z., Y.Z. and X.-B.M. contributed to the experimental setup. T.-C.T., X.-Y.J., Y.-J.T., K.-H.S. and F.C. carried out the experiments and analysed the data. T.-C.T., F.C., X.-Y.J., W.X., C.-Y.W. and X.-F.Z. wrote the manuscript, with input from all authors. X.-B.M., D.-Y.C. and Q.-K.X. coordinated the project, and D.-Y.C. and Q.-K.X. managed the resources. All authors discussed the results and reviewed the manuscript.

\textbf{Competing interests.} The authors declare no competing interests.
\end{acknowledgments}

\appendix

\setcounter{figure}{0}
\setcounter{table}{0}

\renewcommand{\figurename}{Extended Data Fig.}
\renewcommand{\tablename}{Extended Data Table}
\renewcommand{\thefigure}{\arabic{figure}}
\renewcommand{\thetable}{\arabic{table}}

\section{Methods}
\subsection{Experimental Apparatus}
\begin{figure*}[t]
\centering
\includegraphics[width=0.95\textwidth]{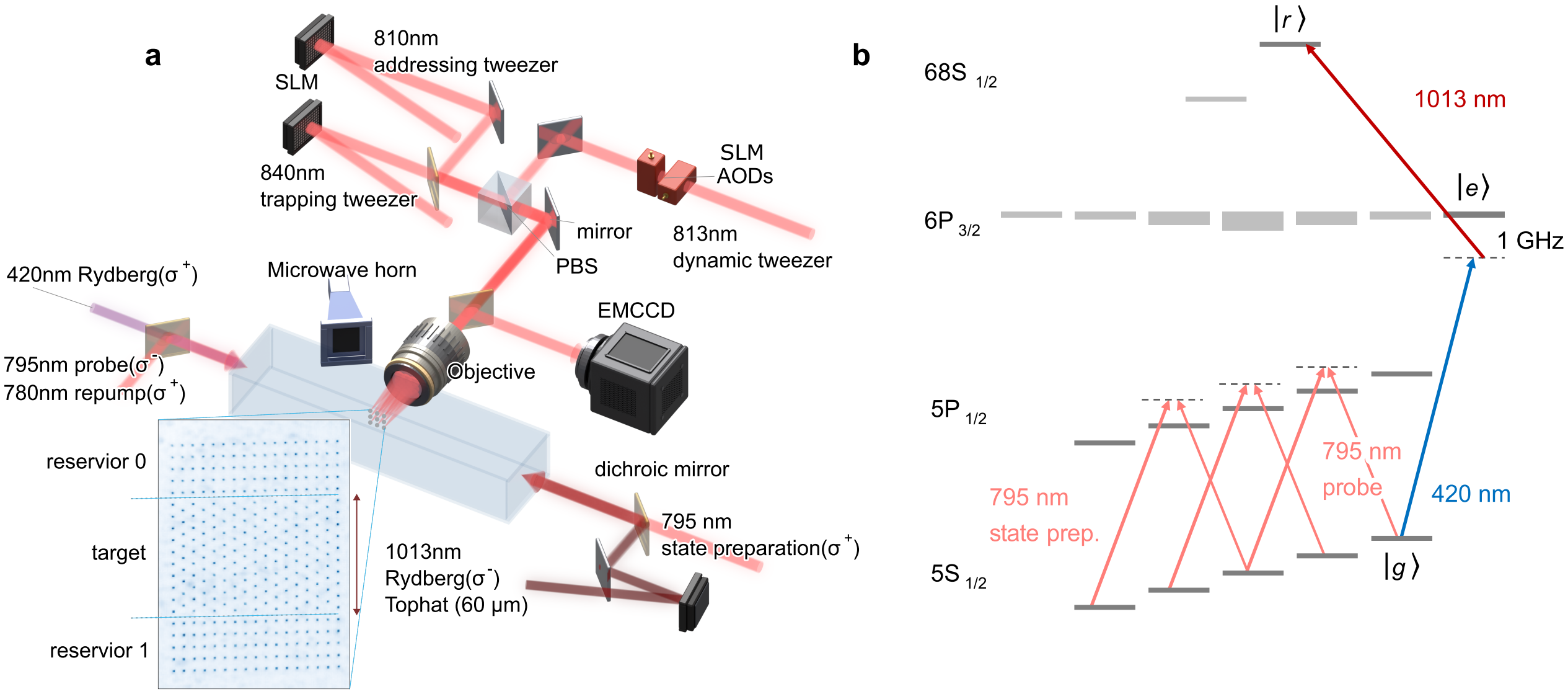}
\caption{\label{fig_apparatus} 
\textbf{Experimental apparatus.} \textbf{a,} Schematic of the main components of the experimental system. The 840-nm loading tweezers and the 810-nm addressing tweezers are combined at a low-pass dichroic mirror. The combined beam is further merged with the 813-nm dynamic tweezer beam using a PBS. An objective focuses the beams and collects the fluorescence light, which is then imaged onto an electron-multiplying CCD (EMCCD) for atom imaging. Two counter-propagating 795-nm beams allow EIT cooling and state preparation. The 420-nm beam and top-hat 1013-nm beam support two-photon ground-Rydberg Rabi oscillations. A microwave horn provides the microwave pulses for enhancing Rydberg state detection. The inset shows an ensemble-averaged fluorescence image of the atoms.
\textbf{b,} Level diagram showing the main atomic manifolds of $^{87}$Rb involved in the experiment.
}
\end{figure*}

Our loading-tweezer beam for single‑atom trapping originates from a free‑running 840-nm fibre laser (Precilaser FL-SF-840-15-CW). The addressing beam, which suppresses local Rydberg excitation, is produced by a free‑running 810-nm diode laser (Toptica TA pro laser). Two independent spatial‑light modulators (SLMs, Hamamatsu X15213)  imprint phase patterns precomputed using the weighted Gerchberg–Saxton (WGS) algorithm~\cite{Nogrette2014SingleAtom} onto the loading and addressing beams, respectively. The two beams are combined at a low-pass dichroic mirror and then merged, via a polarizing beam splitter (PBS), with the 813-nm dynamic tweezer beam, which has orthogonal linear polarization and is steered by a two-axis acousto-optic deflector for atom rearrangement (Extended Data Fig.~\ref{fig_apparatus}\textbf{a}).

A commercial objective, with a numerical aperture (NA) of \num{0.5} (Mitutoyo G Plan Apo 50x), focuses the three tweezer beams and collects atomic fluorescence. The waist of the loading (addressing) beam is estimated to be \SI{1.1}{\micro\meter} (\SI{1.5}{\micro\meter}). At a trap depth of \SI{15}{\mega\hertz}, the loading tweezers show radial and axial trapping frequencies of \SI{80}{\kilo\hertz} and \SI{10}{\kilo\hertz}, respectively. During atomic imaging, fluorescence is reflected off a dichroic mirror (Semrock Di02-R785-25x36), filtered by a set of band‑pass filters, and imaged onto an EMCCD camera (Andor iXon 888).

Precise alignment between distinct tweezer sets is critical for our experiment. While conventional practice relies on optimizing atomic signals for alignment,
we instead implement a purely optical alignment scheme. 
We image the tweezer sets onto a camera at a common focal plane conjugate to the atomic plane. Once different tweezer sets are aligned on the camera, the light-shift and rearrangement filling-ratio signals then concurrently reach their optima. 
After this initial alignment, we observe a slow daily drift of the addressing tweezers, which manifests as a common centre-of-mass shift across all sites. We correct this drift either with motorized mirror mounts or by applying global tilts to the addressing SLM hologram.

\begin{figure*}[t]
\includegraphics[width=0.9\textwidth]{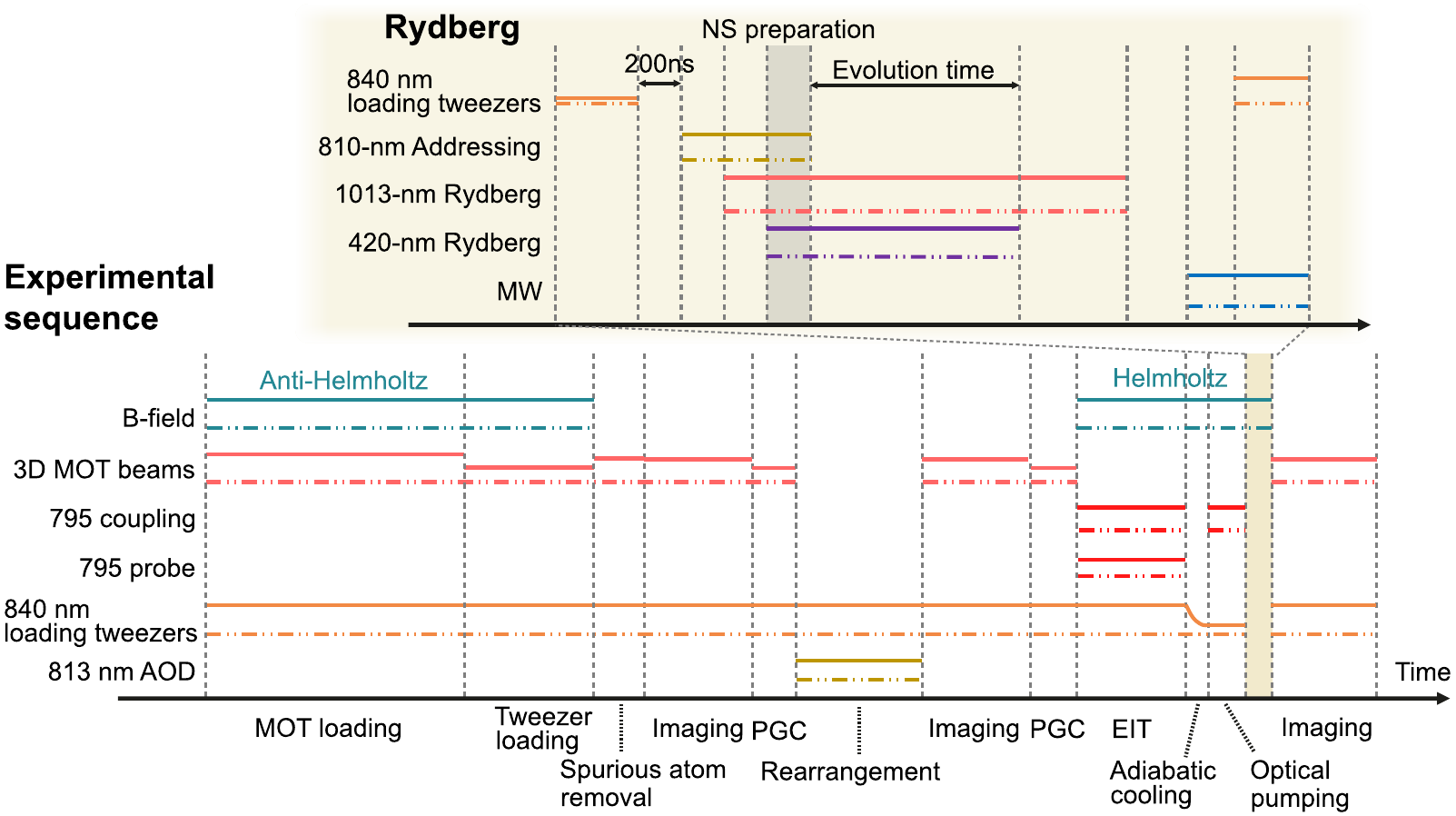}
\centering
\caption{\label{fig_protocol} \textbf{Experimental Sequence. }
A summary of the experimental sequence used in this study, as described in the Methods. The inset shows the detailed pulse sequence used for probing spinon dynamics.
}
\end{figure*}


\subsection{Experimental Sequence}
The experimental procedure is illustrated in Extended Data Fig.~\ref{fig_protocol} and described below.

\textbf{Atom loading and rearrangement.}
Atoms are loaded into a three-dimensional magneto-optical trap (3D-MOT) over \SI{300}{ms} from an atomic beam originating from the 2D-MOT chamber, with the 3D-MOT laser detuned by \SI{-40}{\mega\hertz} for \SI{200}{ms} to lower the atomic temperature and enhance the loading efficiency of the optical-tweezer array. The B field is then ramped to zero within \SI{10}{ms}, and 3D-MOT light detuned by \SI{-20}{\mega\hertz} is applied for \SI{12}{ms} to deplete atoms trapped in spurious off-plane sites. The 3D-MOT beams also serve as the probe light for fluorescence imaging with an exposure time of \SI{60}{ms}. After removing these atoms, we rearrange the atoms into the target array with a maximal parallelism of eight. To enhance the success rate of obtaining a defect-free array, we repeat the rearrangement process. The average filling ratio of the target region saturates after two rounds of rearrangement, reaching above \SI{99}{\percent}, whereas the probability of obtaining a fully defect-free array is about \SI{50}{\percent} (see SI).

\textbf{Cooling and state preparation.}
We cool the atoms in three consecutive steps, namely polarization-gradient cooling (PGC), electromagnetically induced transparency (EIT) aided cooling, and finally adiabatic cooling by ramping down the trap depth of the loading tweezers. After atom rearrangement, we first apply PGC for \SI{20}{\milli\second}, which cools the atoms to \SI{10}{\micro\kelvin}. Subsequently, we ramp the quantization magnetic field to \SI{3}{G} and perform EIT cooling using counter-propagating 795-nm $\sigma^+$ pump and $\sigma^-$ probe beams, both detuned by $\sim\SI{80}{\mega\hertz}$ from the $F=2 \to F'=2$ transition of the D1 line, combined with a 780-nm $\sigma^+$-polarized repump beam driving the $F=1 \to F'=2$ transition of the D2 line. The pump power is approximately nine times the probe power. The \SI{20}{\milli\second}-long EIT cooling stage further reduces the atomic temperature to \SI{5}{\micro\kelvin}. Finally, we adiabatically ramp down the trap depth of the loading tweezers from \SI{800}{\micro\kelvin} to \SI{50}{\micro\kelvin} in \SI{2}{\milli\second}, reducing the atom temperature to \SI{1}{\micro\kelvin}.

The goal of state preparation is to pump the atoms into the $\ket{F=2, m_F=2}$ state. The EIT cooling process preferentially pumps atoms toward the $\ket{F=2, m_F=2}$ state while simultaneously cooling the atoms, achieving \SI{95}{\percent} preparation efficiency. After the adiabatic cooling stage, we introduce a \SI{20}{\micro\second} state-preparation period by keeping the repump laser on and setting the $\sigma^+$ 795-nm pump laser resonant with the $F=2 \rightarrow F'=2$ transition of the D1 line. The use of the $\sigma^+$ 780-nm repump laser is crucial, as it pumps atoms to the $m_F=2$ state by scattering the fewest photons, which minimizes heating during state preparation. We achieve a state-preparation efficiency of \SI{99.8}{\percent}  with an atomic temperature of \SI{1}{\micro\kelvin}. 

\textbf{Coherent Rydberg Excitation.}
The Rydberg excitation configuration is shown in Extended Data Fig.~\ref{fig_apparatus}\textbf{b}. Atoms are excited from the ground state $\ket{F=2, m_F=2}$ to the $\ket{r}=\ket{68S_{1/2},m_J=1/2}$ Rydberg state with counter-propagating $\sigma^+$-polarized 420-nm and $\sigma^-$-polarized 1013-nm Rydberg beams, \SI{1}{GHz} red detuned from the $6P_{3/2}$ intermediate states. 

At the atoms' position, the 420-nm beam has a beam diameter of \SI{600}{\micro\meter}, making it nearly uniform with $\sim\SI{1}{\percent}$ non-uniformity in our $\sim\SI{60}{\micro\meter}$-wide target region. The 1013-nm beam is shaped by an SLM~\cite{Bowman2017Highfidelity} into a 1D flat-top beam with a \SI{65}{\micro\meter} flat-top width and a perpendicular Gaussian width of \SI{30}{\micro\meter}, giving a $\sim$\SI{2}{\percent} non-uniformity across the target region. For these dimensions, the maximum single-photon Rabi frequencies achievable for the 420-nm and 1013-nm beams are $\Omega_{420}=2\pi\times\SI{55}{\mega\hertz}$ and $\Omega_{1013}=2\pi\times\SI{90}{\mega\hertz}$, respectively, giving a uniform two-photon Rabi frequency of up to $\Omega=2\pi\times\SI{2.5}{\mega\hertz}$ across the region.

The Rydberg pulses in our experiments are implemented in a fixed sequence as shown in Extended Data Fig.~\ref{fig_protocol} (inset). First, the loading tweezers are switched off, and the addressing tweezers are switched on, which suppress Rydberg excitation on the selected atoms. The addressing tweezers apply a local light shift $\Delta_l=7\Omega$ on sublattices A and B. The 420-nm pulse is then turned on, followed by the 1013-nm pulse, and the two together drive the non-addressed atoms to the Rydberg state at $\Delta=0$. After \SI{0.188}{\micro\second}, every triangle holds one Rydberg excitation, while the addressed atoms remain in the ground state. We then switch off the addressing beam and quench the detuning to $\Delta=V_0$, which initiates the evolution at the facilitation point. After an evolution time $t$, we terminate the dynamics by turning off the 420-nm beam, followed by the 1013-nm beam. Finally, the loading tweezers are switched back on at a trap depth of \SI{0.8}{\milli\kelvin}, together with a microwave pulse that enhances Rydberg atom loss for Rydberg state detection. Control of the two-photon detuning and the Rabi frequency is realized by modulating the frequency and amplitude of the RF signal, generated by an arbitrary waveform generator (AWG), that drives the 1013-nm acousto-optic modulator (AOM) in a double-pass configuration. The relative delays between the optical pulses are carefully calibrated to compensate for the delays introduced by the finite acoustic-wave propagation speed in the AOMs of each laser path.



\subsection{Experimental imperfections}
\begin{figure*}[t]
\includegraphics[width=0.9\textwidth]{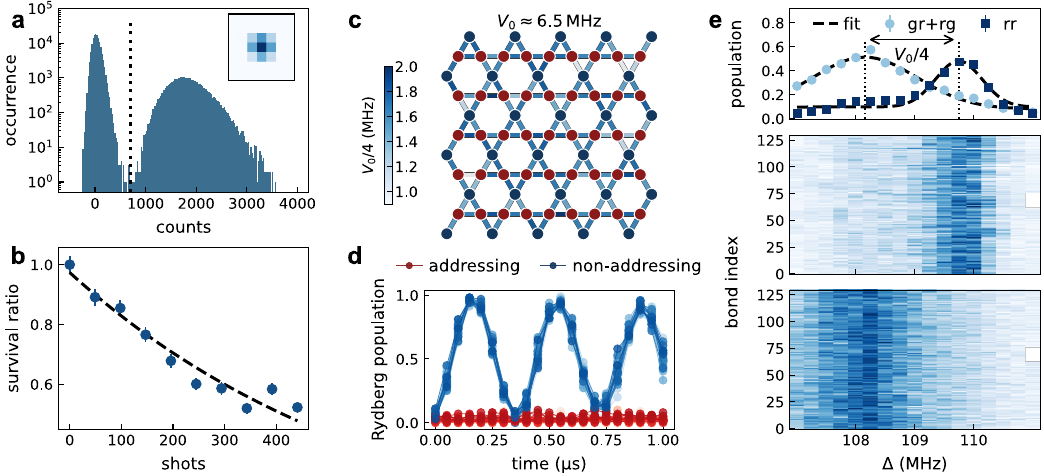}
\centering
\caption{\label{fig_imperfection}
\textbf{Systematic calibration.}
\textbf{a}, Averaged histogram of EMCCD counts. The histogram shows a bimodal distribution corresponding to the absence and presence of an atom, with the dotted line marking the chosen threshold. The imaging infidelity due to the overlap of the two modes is below 0.001. 
The inset shows the convolution kernel used for image analysis.
\textbf{b}, Averaged survival rate after consecutive imaging shots. The survival rate of an atom after a single imaging shot is 0.998 due to the $\sim$ \SI{60}{\second} vacuum-limited lifetime.
\textbf{c}, Spatial distribution of the interaction strengths induced by the positional disorder of the atoms. The red circles represent addressed atoms in the NS preparation stage, while the blue circles represent non-addressed atoms.
\textbf{d}, Performance of selective Rydberg excitation. We observe uniform ground-Rydberg Rabi oscillations of the non-addressed atoms, giving an average Rydberg excitation probability of 0.97. We observe no significant increase in the loss probability of the addressed atoms over a \SI{1}{\micro\second} period. The addressed atoms have an average probability of 0.98 to remain in the ground state without loss.
\textbf{e}, Rydberg resonance spectroscopy. The difference in the 1013-nm drive frequency between the single- and double-Rydberg-excitation resonances corresponds to one-fourth of the interaction strength, $V_0/4$, because the light passes a double-pass acousto-optic modulator and the optical frequency changes by twice the drive frequency. The top panel shows the averaged single- and double-excitation populations of the isolated pairs at different 1013-nm laser frequencies. The middle (bottom) panel shows the double- (single-) excitation population of the pairs in the nine configurations (see SI). }
\end{figure*}

The dynamics of spinons is affected by the presence of experimental imperfections. The spinon propagates predominantly through the resonant facilitation process, with a minor contribution from second-order virtual pair creation and annihilation. The optical tweezers that define the lattice sites are not equally spaced, so the interatomic distances vary across the array. This leads to a spatial distribution of the van der Waals interactions between atoms, as shown in Extended Data Fig.~\ref{fig_imperfection}\textbf{c} (see SI). Such a distribution is the same in every run, so it affects each run identically in the ensemble average. The thermal motion of the atoms adds a component that varies between runs. Because the hopping strength depends on the interatomic distance, thermal motion places the atoms at slightly different initial positions in each run, so that every run realizes a different set of couplings. Within a run these positions are fixed, so the dynamics follows one definite set of couplings. The ensemble average over runs then produces an effective dephasing of the propagation. Another possible source of imperfections is the strong spin-motion coupling under the facilitation condition~\cite{Osterholz2025Collective}. This mechanical force between a pair of Rydberg atoms gives rise to a large acceleration on the order of $10^3 g$, where $g$ is Earth's gravitational acceleration. However, our TDVP simulations, which do not include this mechanical force, reproduce the experimental results without requiring an additional dephasing mechanism, suggesting that this force does not dominate the observed dephasing, probably because the forces are balanced out in the NS background.

We expect single-atom decoherence of the ground-Rydberg manifold to have a minor impact on the spinon dynamics, since the $1/e$ decay time of \SI{12.5}{\micro\second} for the Rabi oscillations and the Ramsey coherence time $T_2^*=\SI{9.4}{\micro\second}$ are significantly longer than our evolution time. Selective excitation adds a separate imperfection. We benchmark it by observing the temporal dynamics of ground-state atoms in the addressed and non-addressed sublattices under a constant driving field with a Rabi frequency of $2\pi\times\SI{2.5}{\mega\hertz}$. The addressing beam suppresses Rydberg excitation of the addressed atoms to \SI{2}{\percent} within \SI{1}{\micro\second}, whereas the non-addressed atoms reach an excitation probability of \SI{97}{\percent} under a $\pi$-pulse (see Extended Data Fig.~\ref{fig_imperfection}\textbf{d}). 

The state preparation and measurement (SPAM) errors also affect our results. Our ground-state detection fidelity is 0.999 conditioned on survival, and an atom survives a single imaging shot with probability 0.998 (see Extended Data Fig.~\ref{fig_imperfection}\textbf{a,b}), while the Rydberg state detection fidelity is above 0.99. The ground state preparation fidelity is 0.998. Since our analysis focuses on dynamics along the main path, which serves as the observation proxy, the influence of SPAM errors is effectively mitigated.

\section{Numerical Simulation}

To capture the dynamics quantitatively, we perform two-dimensional time-dependent variational principle (TDVP)~\cite{Haegeman2011TDVP,Ho2019PeriodicOrbits} simulations of the Rydberg Hamiltonian in Eq.~\eqref{hamiltonian} on the experimental $N=75$ Kagome array, explicitly including the positional disorder of the atoms.
Interatomic couplings are retained through the next-next-nearest-neighbour shell and truncated beyond this range.
The many-body state is represented as a matrix product state (MPS) with a maximum bond dimension $\chi=256$, and its time evolution is implemented with Quantum TEA~\cite{Silvi2019TensorNetworks,Bacilieri2024Qtealeaves,Ballarin2024Qredtea} on NVIDIA GPUs.

The simulations start from the fully polarized ground state $\ket{g}^{\otimes N}$ and use the same addressing sequence as the experiment to prepare the NS background.
We keep the defect sites in the lattice instead of removing them, so that the array geometry and the tensor-network mapping stay unchanged.
Each defect is held in the ground state by a local detuning $\Delta_{l\in\mathrm{defects}}=10V_0\gg\Omega$, which keeps its Rydberg excitation probability below $10^{-3}$, so that the site contributes no appreciable van der Waals interaction.
Specifically, we pin one edge site for the single-spinon case, one site on each of the two opposite edges separated by the measured horizontal distance $\Delta x$ for the spinon--antispinon case, and two adjacent sites on the same edge for the same-charge case.
The remaining sites are prepared in the NS and evolve after the quench with $\Delta=V_0$.

To model the positional disorder, each atom is displaced from its ideal lattice site by a random three-dimensional vector $\delta\mathbf{r}=(\delta x,\delta y,\delta z)$, and the interactions are evaluated from the resulting three-dimensional interatomic separations.
The three components are sampled independently from zero-mean Gaussian distributions with standard deviations $\sigma_x=\sigma_y=\SI{5}{\percent}$ of $a$ and $\sigma_z=\SI{15}{\percent}$ of $a$, according to the measured radial and axial trapping frequencies of the optical tweezers.
The displaced positions are kept fixed during each evolution, while different realizations account for shot-to-shot variations of the array.

\begin{figure*}[t]
\includegraphics[width=0.75\textwidth]{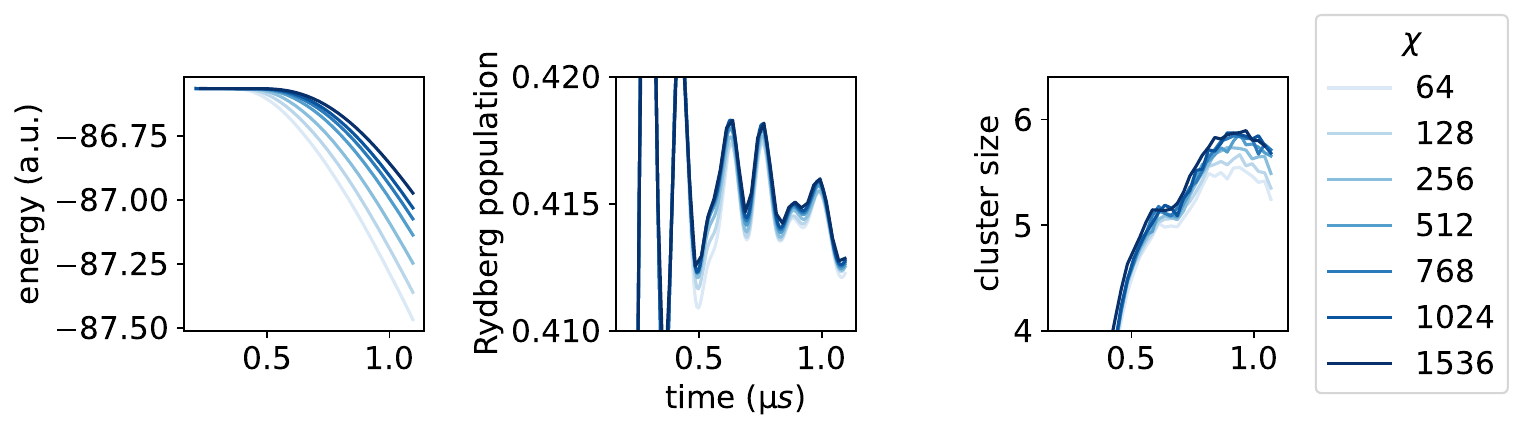}
\centering
\caption{\label{fig_tdvp} \textbf{Convergence of the TDVP simulations with bond dimension.}
Left panel, energy expectation value versus time for different bond dimensions $\chi$, with darker colours denoting larger $\chi$.
Middle panel, the corresponding mean Rydberg population $\overline{n}_\mathrm{ryd}$.
Right panel, the mean cluster size versus time. At each evolution time, cluster sizes are extracted from 10,000 snapshots sampled from the wavefunction and analysed using the same procedure as for the experimental data.}
\end{figure*}

For each of 128 disorder realizations, we evolve the many-body state with TDVP using $\chi=256$ from the initial state. 
For the 75-site system, this bond dimension is relatively small.
Owing to finite-precision and tensor-network truncation errors, energy conservation is not exact. 
At $\chi=1024$, the accumulated energy decay is about $\SI{0.5}{\percent}$. 
We therefore assess convergence directly through the observables of interest. 
Increasing the bond dimension beyond $\chi=256$ changes these observables by less than $\SI{5}{\percent}$, confirming that the truncation error does not affect our conclusions (see Extended Data Fig.~\ref{fig_tdvp} for a detailed
comparison).

From each evolved wavefunction, we sample 100 projective occupation snapshots according to the MPS probability distribution. 
Using the same background subtraction and cluster analysis as in the experiment, we extract the cluster-size distribution and the spatial maps of the background-subtracted Rydberg population $\tilde{n}_{\rm ryd}$ and of the gauge-charge density $\langle Q\rangle$. 
For the two-spinon measurements, we further extract the string-connection probability $P_{\mathrm{connected}}$ and the spinon correlation $\rho_s(\mathbf{r})$.
The results are averaged over all disorder realizations and sampled snapshots, giving a total of 12,800 samples at each evolution time. As shown in the main text, including positional disorder captures the dominant source of experimental imperfections and brings the simulations into quantitative agreement with the single-spinon calibration results, while reproducing the principal multi-spinon trends and the sign structure of the same-charge correlations.

\section{Data Analysis}
\begin{figure}[h]
\centering
\includegraphics[width=\columnwidth]{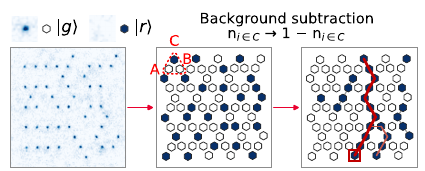}
\caption{\label{fig_data_analysis} \textbf{Data-analysis pipeline}. Single-shot fluorescence images are converted into binary configurations by thresholding and inversion. After subtracting the NS background, the cluster connected to the fixed charge site is extracted: the red box marks the starting point, the red lines denote the cluster of interest, the dark-red part is the main branch, and the grey lines represent clusters in the background.}
\end{figure}

Our data analysis procedures are illustrated in Extended Data Fig.~\ref{fig_data_analysis}.
For the first step, each single-shot fluorescence image is converted into a binary configuration ${n_i}$ by thresholding and inversion, so that $n_i = 1$ ($0$) denotes an atom detected in the Rydberg (ground) state.
To simplify the subsequent data processing, we subtract the NS background by flipping the density on the C sublattice, $n_{i \in C} \to 1 - n_{i \in C}$; the resulting density is denoted by $\tilde n_i$.
Starting from the fixed charge site, a breadth-first search extracts the root-connected cluster of sites with $\tilde n_i = 1$, which also defines whether two spinons are connected.
Each cluster is represented as a graph; branch points are identified by triangle detection, and the graph is decomposed into a main branch, which tracks the propagating charge–string complex, and lateral branches.
For every evolution time and every shot, we extract the main-branch length in number
of sites, which we refer to as the cluster size in the main text, the number of branch points and the endpoints of the branches, which locate the spinons.


\section{Gauge-constraint analysis}

\begin{figure}[h]
\centering
\includegraphics[width=0.94\columnwidth]{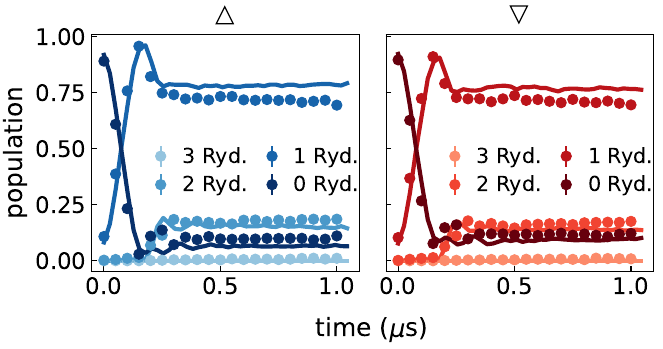}
\caption{\label{fig_lgtrule} 
\textbf{Time-resolved triangle-occupation populations.}
Experimental time evolution of the fractions of up- and down-triangles containing zero, one, two or three Rydberg atoms. Dots (solid lines) denote the experimental (TDVP) results, respectively. 
}
\end{figure}

We examined the LGT rules in Fig.~\ref{fig_introduction}\textbf{e} against the single-spinon propagation dataset in the main text. Extended Data Fig.~\ref{fig_lgtrule} shows the measured time evolution of the fractions of up- and down-triangles containing zero, one, two or three Rydberg excitations. After the quench to the facilitation condition, the one-excitation population becomes dominant and remains the largest component throughout the evolution, while the zero- and two-excitation sectors account for only a small fraction. Threefold occupancy remains negligible, consistent with the additional potential energy $2V_0$ that a triply occupied triangle costs. The evolution of these populations indicates that the dynamics is restricted to the low-energy sector with $N_x\le2$ and obeys the LGT constraints. The up- and down-triangles behave similarly, so the constraint is not biased by the sublattice structure. The solid lines denote the TDVP simulation results, which reproduce the measured trends.

\section{Supplementary Information}
 
\subsection{Atom rearrangement}
\begin{figure}[h]
\centering
\includegraphics[width=\columnwidth]{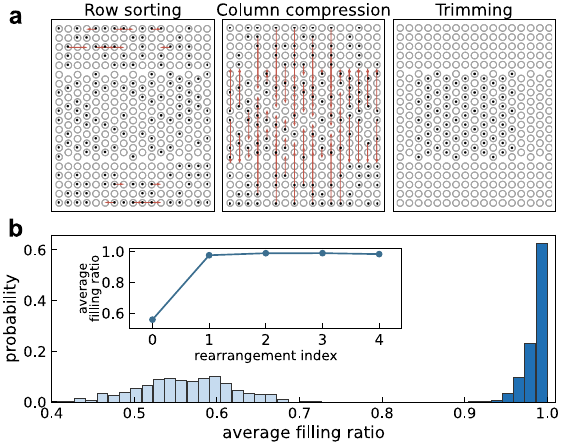}
\caption{\label{fig_re_algorithm} \textbf{Atomic rearrangement}. The loading array is divided into a target region and two reservoir regions. \textbf{a}, Row sorting: a heuristic algorithm moves each atom from its original column to a new column, so that every column has enough atoms for the subsequent column compression. \textbf{b}, Column compression: atoms are compressed into the desired target-array configuration. \textbf{c}, Trimming: excess atoms outside the target array are removed. \textbf{d}, Experimental results of the multi-round rearrangement. The histograms show the distribution of the per-site average filling ratio before (light blue) and after (dark blue) rearrangement; the inset presents the average filling ratio as a function of the number of rearrangement rounds, with each data point averaged over 500 shots.}
\end{figure}

The static array is divided into a triangular target region in the centre and two rectangular reservoir regions above and below it.
Rearrangement proceeds in three steps (Extended Data Fig.~\ref{fig_re_algorithm}\textbf{a}--\textbf{c}). Atoms in the reservoir regions are first repositioned along their rows, so that every column holds enough atoms for the subsequent compression. Atoms are then moved along their columns, compressing the columns until the target region assumes the Kagome configuration. Finally, the excess atoms outside the target region are removed by sweeping a dynamic tweezer along each remaining column or row.

The row sorting and column compression are repeated to suppress residual defects (Extended Data Fig.~\ref{fig_re_algorithm}\textbf{d}). The filling ratio of the target region saturates after two rounds of rearrangement, reaching above \SI{99}{\percent}, and about half of the realizations then contain a fully defect-free array. All data presented here are restricted to experimental realizations with a perfectly rearranged array. The rearrangement of atoms within the same row or column can be done in parallel, and a parallelism of eight is used in this study. The first rearrangement round takes approximately \SI{150}{\milli\second}, and each subsequent round approximately \SI{50}{\milli\second}, limited mainly by the time of collecting and transferring the waveforms from the computer memory to the AWG memory.

\subsection{Rydberg Laser System}
Rydberg excitation in our system is achieved with counter-propagating 420-nm and 1013-nm beams. Both lasers are frequency-locked to the same ultra-low-expansion (ULE) cavity (Menlo Systems ORC-Cubic) using Pound–Drever–Hall (PDH) techniques.

The 1013-nm Rydberg beam is generated by a \SI{45}{\watt} fibre amplifier (Precilaser), seeded by a separate fibre distributed-feedback (DFB) laser (Precilaser). The built-in feedback to the seed laser relies on a piezo, which limits the bandwidth to the kHz range. To increase the locking bandwidth, we insert a fibre-coupled acousto-optic modulator (AOM) at the seed output and use it as the actuator for the fast feedback loop. The loop servo output controls a voltage-controlled oscillator (VCO), whose amplified RF signal drives the fibre AOM. After the high-power fibre amplifier, a double-pass AOM provides switching, frequency modulation, and amplitude modulation via an arbitrary waveform generator (AWG, Spectrum). The beam is then coupled into an NKT photonic crystal fibre and delivered to the experiment table. Although more than \SI{30}{\watt} of 1013-nm light is available before fibre coupling, the transmitted power saturates at \SI{8}{\watt} because of stimulated Brillouin scattering (SBS) in the fibre. We expect higher transmission once we replace the \SI{10}{m} NKT fibre with a shorter one.

To generate the 420-nm beam, an 840-nm fundamental beam is first produced by sum-frequency generation of 1544-nm light from a fibre external-cavity laser (FECL) and 1844-nm light from a fibre DFB laser. This 840-nm beam is subsequently frequency-doubled to \SI{420}{nm} via resonant second-harmonic generation (SHG). The 1544-nm FECL enables high-bandwidth feedback through current modulation during PDH locking to the ULE cavity. A single-pass AOM provides fast switching of the 420-nm light, which is then delivered to the experiment table through an \SI{8}{m} fibre. The usable 420-nm power for Rydberg excitation saturates at around \SI{150}{mW} because of SBS. 

To suppress shot-to-shot power drifts of the Rydberg lasers, we stabilize the power of both Rydberg beams at the start of each experimental cycle. The feedback loop is implemented using a Red Pitaya FPGA development board and the PyRPL software package. Each cycle begins with a \SI{10}{ms} power stabilization period, during which the Red Pitaya PID loop is activated and stabilizes the laser power at a calibrated setpoint. The power of the 420-nm and 1013-nm beams is sampled by photodiodes on the experiment table, and power adjustments are achieved with voltage-variable attenuators. When this period ends, a TTL pulse holds the servo output at its current value until the next stabilization period. This approach reduces shot-to-shot power fluctuations to below \SI{1}{\percent}. 

In addition to slow drifts, we observe fast power noise on the 420-nm beam. To suppress this noise, we place an additional AOM directly at the output of the SHG cavity and operate it in the Raman–Nath configuration. We implement a high-bandwidth feedback loop that suppresses fast power fluctuations. This fast loop is always active, serving as a pre-stabilization stage for the 420-nm beam.

\begin{figure*}[t]
\centering
\includegraphics[width=0.85\textwidth]{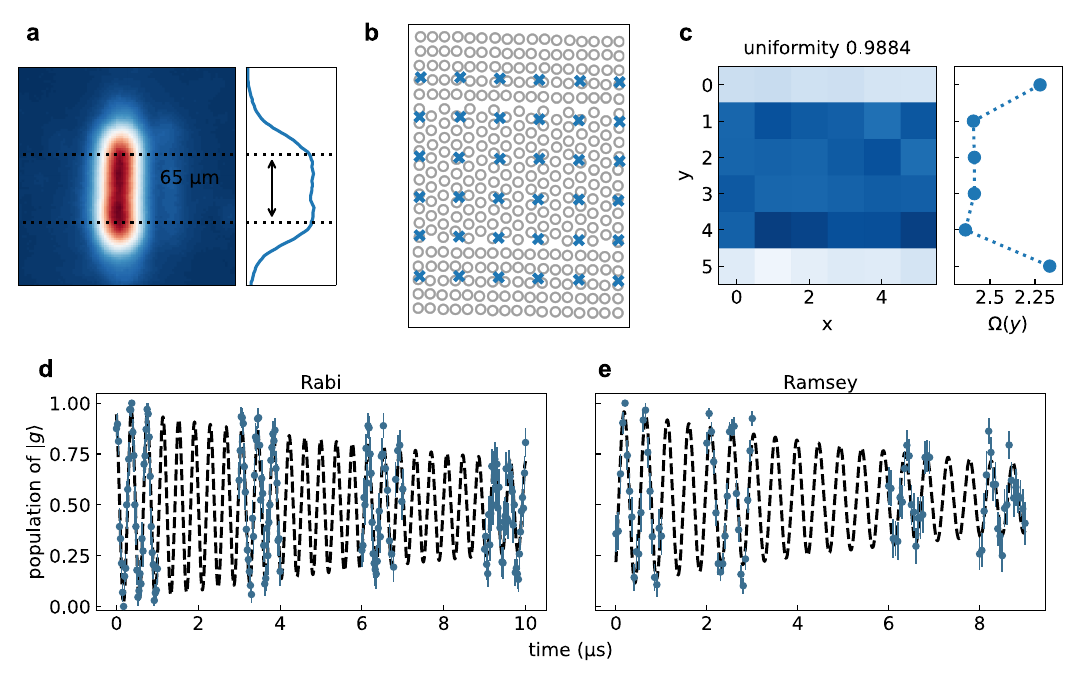}
\caption{\label{fig_tophat}
\textbf{Calibration of the 1013-nm beam and coherent Rydberg excitation.}
\textbf{a}, Captured beam intensity at the atomic plane (left) and intensity profile along the flat-top axis (right). The dotted lines delimit the \SI{65}{\micro\meter} flat-top region.
\textbf{b}, Positions of the experimental array (grey circles) and the $6\times6$ calibration array (blue crosses), which has a lattice spacing of \SI{19}{\micro\meter}.
\textbf{c}, Spatial map of the measured two-photon Rabi frequency (left) and its average for each row (right). The Rabi-frequency uniformity across the central four rows within the flat-top region is 0.9884.
\textbf{d,e}, Ground-state population during Rabi oscillations (\textbf{d}) and Ramsey interferometry (\textbf{e}). 
Dashed fits yield a Rabi $1/e$ decay time of \SI{12.5}{\micro\second} and $T_2^*=\SI{9.4}{\micro\second}$. 
}
\end{figure*}

\subsection{Rydberg Beam Shaping}
We shape the Rydberg beams to excite the target region homogeneously. The 420-nm beam traverses the full length of the 2D-MOT cell and the differential pumping tube before it reaches the atoms (Extended Data Fig.~\ref{fig_apparatus}\textbf{a}). This long optical path prevents active wavefront shaping with an SLM at the atomic plane. We therefore collimate the 420-nm beam to a diameter of \SI{600}{\micro\meter} at the atomic plane, about ten times the width of the \SI{60}{\micro\meter} target region.

The 1013-nm beam is shaped by an SLM into a one-dimensional flat-top profile of \SI{65}{\micro\meter} along the lattice direction, slightly wider than the target region, with a Gaussian width of \SI{30}{\micro\meter} in the perpendicular direction (Extended Data Fig.~\ref{fig_tophat}). The hologram is computed by setting a target field of uniform amplitude and constant phase in the atomic plane, following a procedure similar to that of Ref.~\cite{Bowman2017Highfidelity}. Using a flip mirror, we image the intensity distribution at the atomic plane onto a camera. We optimize the beam homogeneity by adjusting the lateral shifts, the beam-size parameters and the weights of the flat-top region in our hologram-generation algorithm. The Zernike coefficients on the SLM are also optimized to compensate for optical aberrations. With this passive optimization, we achieve an intensity non-uniformity of about 2\%, corresponding to a measured Rabi-frequency uniformity of 0.988 across the target region.

\subsection{Spatial Distribution of Interaction Strengths}
We determine the interaction strengths by Rydberg resonance spectroscopy of isolated pairs. The pairs are driven at a reduced Rabi frequency of $\Omega/2$, which narrows the resonance enough to resolve the shift produced by the interaction. The resonance frequency for a doubly excited state is shifted by $V_0/2$ from the singly excited resonance in the optical frequency. The 1013-nm light passes an acousto-optic modulator in a double-pass configuration, so the two resonances appear at a separation of $V_0/4$ in the 1013-nm drive frequency (Extended Data Fig.~\ref{fig_imperfection}\textbf{e}).

To obtain the interaction strength for every pair of the triangular lattice, we decompose the array into nine configurations in which the atoms form isolated pairs separated by at least $2a$, where $a$ is the lattice constant. At this separation the interaction between different pairs is an order of magnitude smaller than $V_0$, and is neglected. The mean value of the measured nearest-neighbour interaction is $V_0=2\pi\times\SI{6.5}{\mega\hertz}$, and its value varies across the array with a relative standard deviation of about \SI{12}{\percent} (Extended Data Fig.~\ref{fig_imperfection}\textbf{c}).

\subsection{Additional Experiments on Vacuum Fluctuations and Spinon--string Dynamics}
\subsubsection{Vacuum Fluctuations} 
\begin{figure*}[tbp]
\centering
\includegraphics[width=0.85\textwidth]{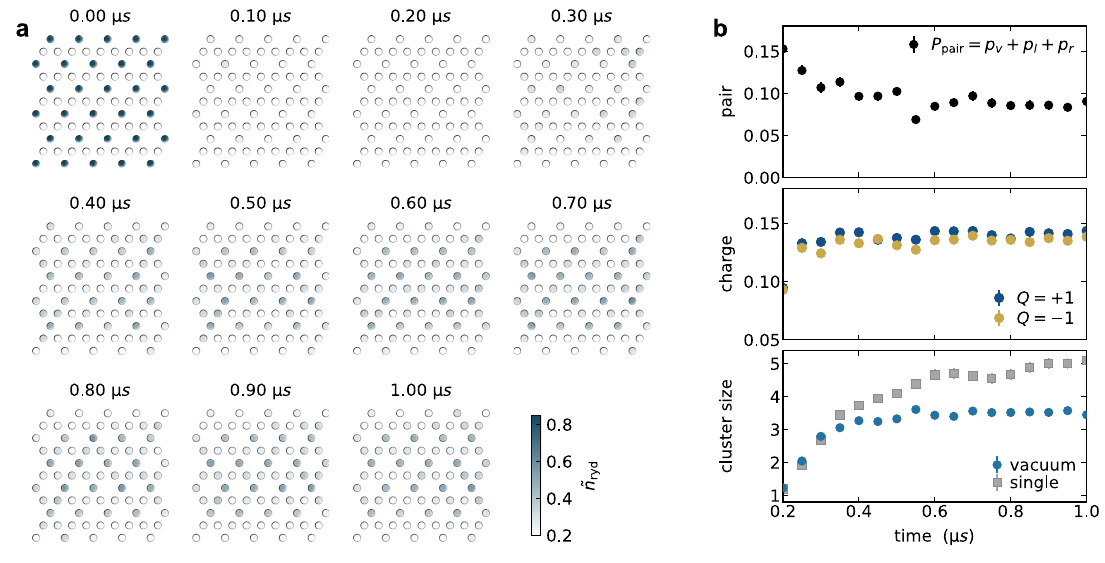}
\caption{\label{fig_vacuum} 
\textbf{Vacuum Fluctuations in the Nematic State.} 
\textbf{a}, Time evolution of the background-subtracted Rydberg population $\tilde n_{\rm ryd}$.
\textbf{b}, Time evolution after the quench. Top, total pair probability $P_{\mathrm{pair}}=p_v+p_l+p_r$ (black circles). 
Middle, populations of the $Q=+1$ (blue circles) and $Q=-1$ (yellow circles) charges. 
Bottom, mean cluster size for the vacuum (blue circles) and the single-spinon case (grey squares).
The vacuum markers denote experimental data from 500 shots.
  }
\end{figure*}

The nematic state (NS) provides the charge-neutral reference vacuum of the lattice gauge theory. 
With the Rabi term on, the NS is no longer a ground state because the Rabi coupling generates spinon--antispinon pairs at an energy cost of $V_0$ and thereby contributes to vacuum fluctuations. 
We therefore prepare the same NS without an edge defect, quench it to $\Delta=V_0$, and monitor the resulting vacuum dynamics. 
Extended Data Fig.~\ref{fig_vacuum}\textbf{a} shows the evolution of the background-subtracted Rydberg population $\tilde n_{\rm ryd}$. The fluctuations are stronger in the bulk than near the edges, because the open-boundary condition reduces the local connectivity at the edges.

These fluctuations occur in three pair configurations: vertical \(\pairatomic{0}{}{0}{0}{0}{0}{0}\) (v), left \(\pairatomic{-120}{}{1}{0}{1}{1}{0}\) (l) and right \(\pairatomic{120}{}{1}{1}{0}{0}{1}\) (r). Pair excitations appear immediately after the quench. The population of the three pair configurations, $P_{\mathrm{pair}} = p_{v} + p_{l} + p_{r}$, decays with time (top panel of Extended Data Fig.~\ref{fig_vacuum}\textbf{b}). However, the populations of $Q=+1$ and $Q=-1$ remain nearly equal and each exceeds $P_{\mathrm{pair}}$ (middle panel of Extended Data Fig.~\ref{fig_vacuum}\textbf{b}). Since every pair contains one spinon of each sign, both charge populations count all pairs, bound or separated, whereas $P_{\mathrm{pair}}$ counts only the bound ones. The excess therefore means that some pairs have separated. The separated charges remain connected by strings but propagate as distinct endpoints, consistent with the deconfined dynamics of the quenched vacuum.

To quantify the deconfined dynamics, we repeat the cluster analysis with every array site serving in turn as a seed. For each seed, we extract the connected cluster containing that site and identify its main branch, taking the cluster size $L$ to be the length of this branch, as in the main text. Averaged over all seeds, the mean cluster size $\overline{L}$ grows after the quench and saturates at $\overline{L}\approx3$, indicating that the spinon and its antispinon each propagate by approximately one lattice site in opposite directions while remaining connected by a string. The spinon and the antispinon still propagate as they do in the single-spinon case. However, the mean cluster size in the vacuum is smaller. This is expected because the pair arises from vacuum fluctuations and is not prepared deterministically.

\subsubsection{Scattering Between a Spinon and a String}

\begin{figure*}[tbp]
\centering
\includegraphics[width=0.85\textwidth]{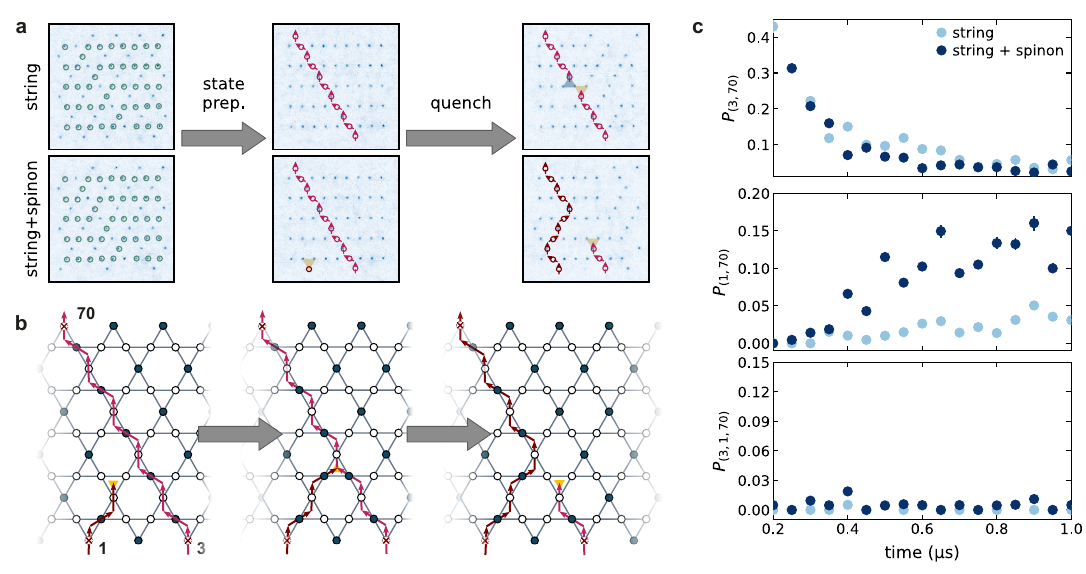}
\caption{\label{fig_string_spinon}
\textbf{Interaction between a spinon and a string.}
\textbf{a}, Experimental snapshots of state preparation and representative post-quench outcomes for a string alone (top) and with an additional spinon (bottom), illustrating string breaking and spinon--string collision, respectively.
Green circles mark the sites where the local light shift $\Delta_l$ is applied.
\textbf{b}, Schematic diagram of scattering between a spinon and a static string, with the boundary sites labelled 1, 3 and 70.
\textbf{c}, Connection probabilities as a function of evolution time for a static string alone (light blue) and with an additional spinon (dark blue).
The top, middle and bottom panels show $P_{(3,70)}$ for the original static string, $P_{(1,70)}$ for connection to the additional spinon's boundary site, and $P_{(3,1,70)}$ for the intermediate configuration, respectively.
Each marker denotes experimental data from 500 shots.
}
\end{figure*}

We first prepared a single static string by changing the pattern of the addressing tweezers to define its path and leaving boundary sites 3 and 70 unoccupied to anchor its ends (Extended Data Fig.~\ref{fig_string_spinon}\textbf{a}, top panel).
The tension energy per site is small, so lengthening the string costs little.
Vacuum fluctuations can nevertheless break it into disconnected segments after the quench (see Extended Data Fig.~\ref{fig_string_spinon}\textbf{c}, top panel).
Some of the observed disconnected configurations may also reflect imperfect string preparation.

To probe how a spinon modifies this behaviour, we prepared the same string together with an additional spinon (Extended Data Fig.~\ref{fig_string_spinon}\textbf{a,b}), whose own string was anchored at boundary site 1. After the quench, sites 1 and 70 became connected (see the middle panel of Extended Data Fig.~\ref{fig_string_spinon}\textbf{c}). There are two possible channels that can connect sites 1 and 70. In the first channel, the injected spinon from site~1 scatters off the intact string, and its string reconnects with the string anchored at site~3 into a single three-pronged junction that links sites~1, 3 and~70. This junction is an intermediate state. It then breaks into a string connecting sites~1 and~70 and leaves behind a spinon of the same sign as the injected one, with its string still anchored at site~3. In the second channel, the original string breaks first, and the injected spinon annihilates with the oppositely charged spinon on the segment anchored at site~70, so no junction intermediate forms. With the additional spinon, $P_{(3,70)}$ decreased more rapidly, indicating faster string breaking in the presence of a spinon (Extended Data Fig.~\ref{fig_string_spinon}\textbf{c}, top panel). The junction is a short-lived intermediate state, so few shots capture it and its population in the bottom panel of Extended Data Fig.~\ref{fig_string_spinon}\textbf{c} is not resolved above the measurement uncertainty.
The two channels remain indistinguishable in the present data.

\subsection{Extended Data of the main text}
Here we present the experimental data that are not shown in the main text, together with the operational definitions used in the analysis.

\begin{figure*}[tbp]
\includegraphics[width=\textwidth]{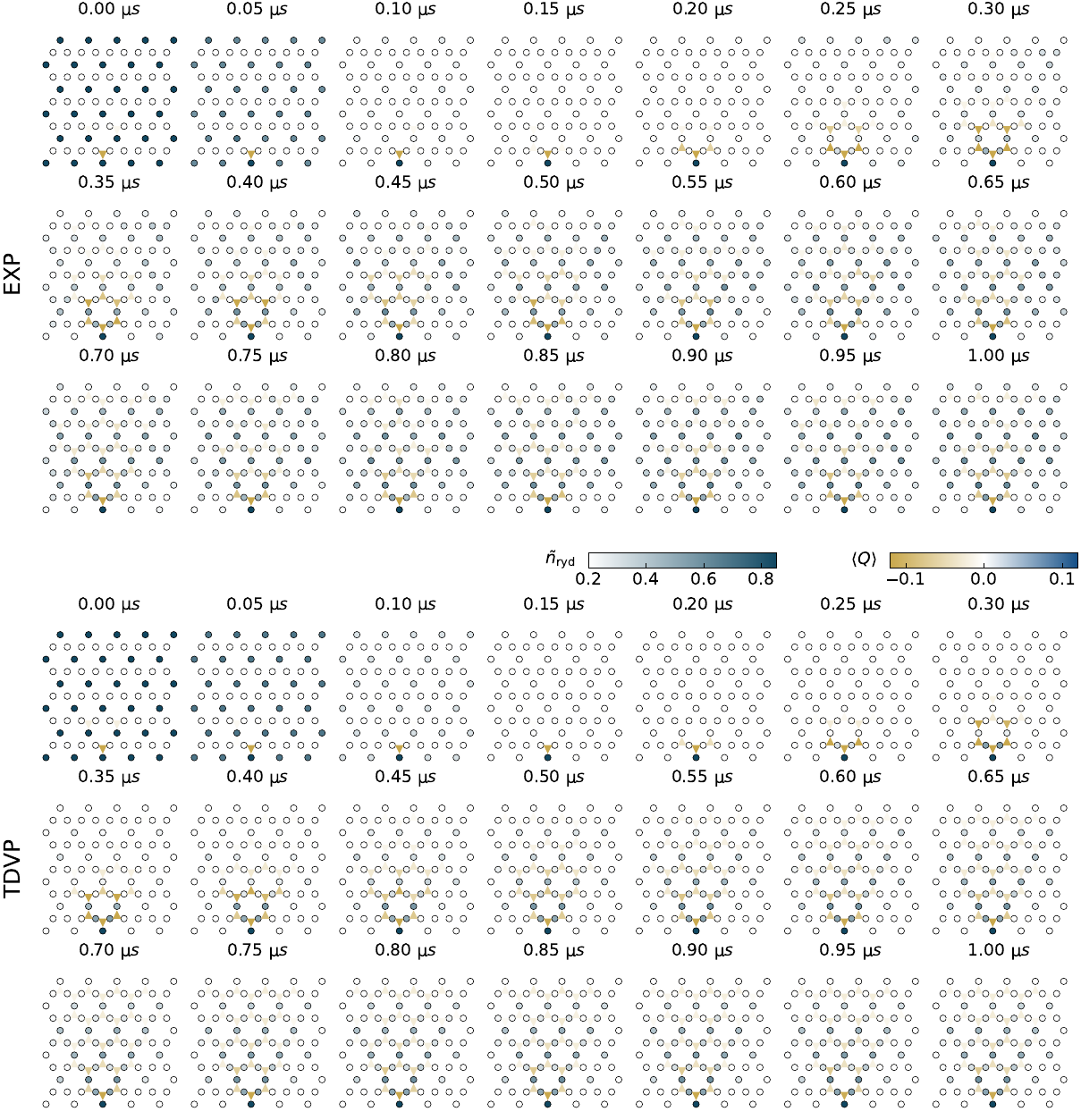}
\centering
\caption{\label{fig_si_single}
\textbf{Time evolution of a single spinon and its string.}
The upper and lower panels show spatial maps from the experiment and
time-dependent variational principle (TDVP) simulations, respectively,
at each measurement time.
Circles show the background-subtracted Rydberg population
$\tilde{n}_{\mathrm{ryd}}$, and triangles show the mean gauge charge
$\langle Q\rangle$ at string endpoints.
}
\end{figure*}

\textbf{Extended data for single-spinon propagation. }Extended Data Fig.~\ref{fig_si_single} shows the experimental and TDVP spatial maps at every measurement time, extending the three time points of Fig.~\ref{fig_singlecharge}\textbf{c}. The background-subtracted Rydberg population $\tilde n_\mathrm{ryd}$ remains concentrated inside the propagation cone, and the gauge charge $\langle Q\rangle$ stays at the string endpoint as it moves. 

 \textbf{Classification into six event classes.}
The clusters are identified from the string indicator $\tilde{s}$, defined on the lattice graph $\mathcal{G}$. Here $\tilde{s}$ is obtained from the raw occupancy bitstring $s$ by the background subtraction described in Methods, so that the two differ only by the NS background. We denote the clusters rooted at the pinned defects $U$ and $D$ by $\mathcal{C}_U$ and $\mathcal{C}_D$, respectively. These coincide when the two defects are connected. We first determine the connectivity indicator $B$, setting $B=1$ if the two defects belong to the same cluster and $B=0$ otherwise. Disconnected configurations ($B=0$) are classified as escape, encounter or separated events. Connected configurations ($B=1$) are classified as spinon--antispinon (SA) annihilation, spinon--string (SS) collision or multi-branch (MB) connection, according to charge neutralization and the junction structure of the backbone connecting $U$ and $D$. Extended Data Table~\ref{tab:event_classification} specifies the operational criteria and their order of application, ensuring that each shot is assigned to exactly one event class.

\begin{table}[tbp]
\centering
\caption{\label{tab:event_classification}
\textbf{Single-shot event classification.}
}
\footnotesize
\begin{minipage}{\columnwidth}
\setlength{\parindent}{0pt}
\setlength{\parskip}{0pt}
\def\pcode#1#2{%
  \makebox[0.62cm][r]{#1}%
  \hspace{0.16cm}%
  \parbox[t]{\dimexpr\linewidth-0.78cm\relax}{\raggedright #2}%
  \par\vspace{0.14em}}
\makebox[0.62cm][r]{\textbf{Line}}\hspace{0.16cm}%
\parbox[t]{\dimexpr\linewidth-0.78cm\relax}{\textbf{Classification procedure}}%
\par\vspace{0.25em}\hrule\vspace{0.3em}

\pcode{1}{\textbf{input} $s$, $\tilde{s}$, $U$ and $D$,
and $\mathcal{G}$}

\pcode{2}{Mark $U$ and $D$ as string sites, set their charges to zero, and
grow clusters $\mathcal{C}_{U}$ and $\mathcal{C}_{D}$ in $\mathcal{G}$.
Let $\mathcal{P}_{U}$ and $\mathcal{P}_{D}$ denote their main string paths}

\pcode{3}{$B\leftarrow(D\in\mathcal{C}_{U})\lor
(U\in\mathcal{C}_{D})$}

\pcode{4}{\textbf{if} $B=0$:}

\pcode{5}{\quad\textbf{if} $\mathcal{P}_{U}$ or $\mathcal{P}_{D}$ reaches
an open boundary other than its own seed boundary, \textbf{return} escape}

\pcode{6}{\quad\textbf{if} the endpoint charges have opposite signs and are
dual-graph adjacent, \textbf{return} encounter;
\textbf{otherwise return} separated}

\pcode{7}{\textbf{if} $B=1$:}

\pcode{8}{\quad\textbf{if} the cluster has no three-pronged junction and at most
one residual endpoint charge of each sign, \textbf{return} SA}

\pcode{9}{\quad Let $N_{j}$ be the number of three-pronged junctions
on the shortest $U$--$D$ path that disconnect $U$ and $D$ when removed}

\pcode{10}{\quad\textbf{if} $N_{j} = 1$, \textbf{return}
SS; \textbf{otherwise return} MB}

\vspace{0.1em}\hrule\vspace{0.35em}

\end{minipage}
\end{table}

\begin{figure*}[tbp]
\includegraphics[width=\textwidth]{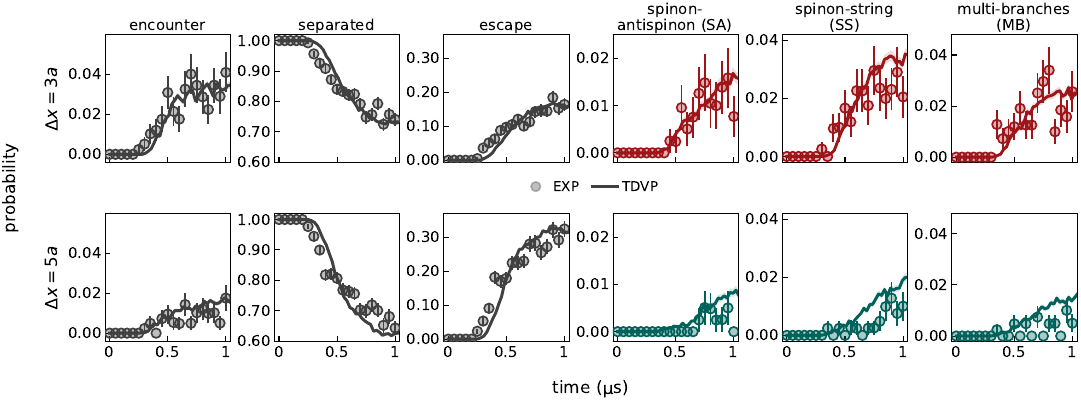}
\centering
\caption{\label{fig_si_dx1dx2}
\textbf{Time evolution of the six event probabilities at two defect separations.}
The upper and lower rows show results for horizontal separations
between the two boundary defects of $\Delta x=3a$ and $\Delta x=5a$,
respectively.
From left to right, the columns show the probabilities of encounter,
separated, escape, spinon--antispinon (SA), spinon--string (SS)
and multi-branch (MB) events.
Each marker shows an experimental probability estimated from 1000 shots.
Solid lines show the TDVP results.
}
\end{figure*}

\textbf{Extended data for the six event classes.} Extended Data Fig.~\ref{fig_si_dx1dx2} compares the time-resolved probabilities of all six event classes at $\Delta x=3a$ and $5a$, the two separations not shown in Fig.~\ref{fig_twocharge_opposite_sides}\textbf{e}, with the TDVP results. The experimental trends are broadly reproduced by the simulation at both separations.

\subsection{Lattice Gauge Theory Mapping}
\label{app:gauge_mapping}

At $\Delta=V_0$, the Kagome Rydberg array in the one-third-filling regime admits a gauge-theory interpretation similar to the construction relating the Kagome XXZ model at its deconfined quantum critical point to the easy-plane NCCP$^1$ theory~\cite{zhang18}. Here we use the underlying lattice gauge mapping
to establish the connection between our experimental system and a compact U(1) lattice gauge theory.

We first retain the nearest-neighbour interaction and take a uniform detuning. Every Kagome bond belongs to one triangle, whereas every site is shared by an up and a down triangle. At $\Delta=V_0$, the potential terms in the Hamiltonian become
\begin{align}
    H_0
    &=V_0\sum_{\langle l,l'\rangle}n_l n_{l'}
      -V_0\sum_l n_l \nonumber\\
    &=\frac{V_0}{2}\sum_x(N_x-1)^2+\mathrm{const.},
    \label{eq:app_completed_square}
\end{align}
where $N_x=\sum_{l\in x}n_l$ counts the Rydberg
excitations on triangle $x$. The local minimum has $N_x=1$. A triangle with $N_x=0$ or $2$ costs the same energy $V_0/2$, whereas the fully occupied configuration costs $2V_0$.

The triangle centres form a bipartite honeycomb lattice. Each Kagome site $l$ corresponds to a honeycomb link $\langle x,x'\rangle$, oriented from a down triangle $x$ to an up triangle $x'$. Using spin-$1/2$ operators, we define
\begin{align}
    S^+_{\langle x,x'\rangle}
        &=\ket{r_l}\bra{g_l},\\
    S^z_{\langle x,x'\rangle}
        &=n_l-\frac12.
\end{align}
The oriented electric field is
\begin{equation}
    \mathcal E_{xx'}
    =S^z_{\langle x,x'\rangle}+\frac16
    =n_l-\frac13,
    \qquad
    \mathcal E_{x'x}=-\mathcal E_{xx'}.
    \label{eq:app_charge_field_definition}
\end{equation}
Following the conventional Gauss law, we define the
gauge charge through the net outgoing electric flux:
\begin{equation}
    Q_x=\sum_{y:\langle xy\rangle}\mathcal E_{xy}
       =\eta_x(N_x-1),
    \label{eq:app_exact_gauss_law}
\end{equation}
where $\eta_x=-1$ for up triangles and $+1$ for down
triangles. Positive charges are therefore sources
and negative charges are sinks of electric flux.
The triangle-constraint energy becomes
$H_0=(V_0/2)\sum_xQ_x^2$, up to a constant.

A local atomic flip changes the electric field on one link by one unit and changes the charges on its two endpoints by equal and opposite amounts. In particular, $S^+_{\langle x,x'\rangle}$ raises $\mathcal E_{xx'}$, giving $\Delta Q_x=+1$ at the down triangle and $\Delta Q_{x'}=-1$ at the up triangle. The two allowed field values, $-1/3$ and $2/3$, can be obtained as the low-energy sector of a compact U(1) field with $\mathcal E\in\mathbb Z-1/3$ and a
large penalty $W(\mathcal E-1/6)^2$. Within this
two-state sector, the projected shift operators
$e^{\pm iA_{xx'}}$ act as
$S^\pm_{\langle x,x'\rangle}$.

To express the matter processes explicitly, we introduce
auxiliary bosonic fields $\psi_x$ and $\bar\psi_x$,
whose creation operators carry positive and negative
gauge charge, respectively:
$Q_x=\psi_x^\dagger\psi_x-\bar\psi_x^\dagger\bar\psi_x.$
The retained local matter space satisfies
$\psi_x^\dagger\psi_x+
\bar\psi_x^\dagger\bar\psi_x\leq1$.
The auxiliary fields obey canonical bosonic algebra,
with operator products evaluated before projection.

For an oriented link $\langle x,x'\rangle$,
the Rabi term becomes
\begin{align}
    H_\Omega
    ={}&\frac{\Omega}{2}
    \sum_{\langle x,x'\rangle}\Bigl(
      \psi_x^\dagger S^+_{\langle x,x'\rangle}\psi_{x'}
      +\bar\psi_{x'}^\dagger
       S^+_{\langle x,x'\rangle}\bar\psi_x
      \nonumber\\
    &+\psi_x^\dagger
       S^+_{\langle x,x'\rangle}\bar\psi_{x'}^\dagger
      +\bar\psi_x S^+_{\langle x,x'\rangle}\psi_{x'}
      +\mathrm{H.c.}\Bigr).
    \label{eq:app_matter_hamiltonian}
\end{align}
The first two terms describe the motion of positive
and negative charges. The third creates an oppositely
charged pair, and the fourth annihilates one.
Each term containing $S^+_{\langle x,x'\rangle}$
increases the matter charge at $x$ by one and decreases
that at $x'$ by one, matching the changes in outgoing
electric flux. The Hamiltonian therefore preserves
the Gauss-law constraint
$G_x=\sum_y\mathcal E_{xy}-Q_x=0$.

The full gauge Hamiltonian is
\begin{align}
    H_{\rm LGT}
    =H_\Omega
    &+\frac{V_0}{2}\sum_xQ_x^2+H_{\rm G},
    \label{eq:app_lgt_hamiltonian}
\end{align}
where
$H_{\rm G}
    =\sum_{\substack{l<l'\\
          (l,l')\notin\mathrm{n.n.}}}
      V_{l,l'}n_l n_{l'}$
retains the interactions beyond nearest neighbours.
In the regime considered here, these interactions
favour the nematic background and determine
the energetic cost of string configurations,
including the tension and interactions of strings.

In gauge-theory language, the nematic state is a
charge-free, polarized electric-field background.
Strings are connected paths of altered flux relative
to this background, allowing their configurations
to be reconstructed directly from occupation snapshots.
Within the retained Hilbert space satisfying Gauss's
law, this gauge representation reproduces the matrix
elements of the projected Rydberg Hamiltonian.
Virtual transitions through the excluded higher-energy
configurations generate corrections beyond this
projection.

\subsection{Effective Model of Single-spinon Propagation}
\label{app:effective_model}

This section describes the propagation of a single spinon that remains connected to the fixed boundary defect by one string. Following the cluster definition in the main text, we take $L$ to be the number of sites along the main branch. Side branches and additional spinon--antispinon pairs are excluded from this restricted description.

The string grows by one site at a time.
At every other step the extension offers two transverse directions, and at the intervening steps the continuation is forced, following the connectivity of the Kagome lattice.
We encode the two directions by $\Uparrow$ and $\Downarrow$, and the forced step by $\varnothing$. A configuration is written as
\begin{equation}
    \ket{\mathcal C_L}
    =\ket{s_1,\ldots,s_{L}},
    \label{eq:app_free_string_basis}
\end{equation}
where $s_j\in\{\Uparrow,\Downarrow\}$ for even $j$ and $s_j=\varnothing$ for odd $j$. 

A single Rabi flip extends or retracts the string by one site. Beyond the direct hopping, some virtual processes that create spinon--antispinon pairs also contribute. We retain these contributions to second order. Of the two time orderings of successive Rabi flips, one passes through an allowed intermediate configuration, and the resulting path is already generated by repeated first-order hopping. The reverse ordering instead creates a virtual spinon--antispinon pair. The second flip then annihilates the original spinon together with the antispinon of this virtual pair, leaving a spinon displaced by two sites and producing a direct transition between configurations of sizes $L$ and $L+2$. At $\Delta=V_0$, the additional pair costs $V_0$ in the nearest-neighbour limit, giving
\begin{equation}
    \bra{\mathcal C_{L+2}}H^{(2)}
    \ket{\mathcal C_L}
    =-\frac{(\Omega/2)^2}{V_0}.
    \label{eq:app_second_order_endpoint}
\end{equation}
Combining the first-order hopping with this second-order coefficient accounts for the motion of the spinon.
The string contributes additional terms, which we discuss below, and the total Hamiltonian reads
\begin{align}
    H_{\mathrm{str}}={}&
    \frac{\Omega}{2}\sum_{q\in\{\Uparrow,\Downarrow,\varnothing\}}
       \left(h_q^\dagger+h_q\right)
    -\frac{(\Omega/2)^2}{V_0}\sum_{q'\in\{\Uparrow,\Downarrow\}}
       \left(h_{2,q'}^\dagger+h_{2,q'}\right)
       \nonumber\\
    &+TL
    -J_z\sum_{j\in\mathrm{even}}
       (S_j^zS_{j+2}^z-\frac14)
       \nonumber\\
    &-\frac{J_{xy}}{2}\sum_{j\in\mathrm{even}}
       \left(S_j^+S_{j+2}^-+\mathrm{H.c.}\right).
    \label{eq:app_full_string_hamiltonian}
\end{align} 

The operator $h_q^\dagger$ extends the string by one site. For odd $L$, it appends $q=\Uparrow$ or $\Downarrow$; for even $L$, it appends $q=\varnothing$. It acts as zero when the appended symbol is not allowed. Its adjoint retracts the terminal site, without removing the fixed root. The operator $h_{2,q}^\dagger$ extends the string by two sites, appending $(q,\varnothing)$ for odd $L$ and $(\varnothing,q)$ for even $L$, with $q\in\{\Uparrow,\Downarrow\}$.

The term $TL$ is the tension energy. We define $T$ as the bulk energy cost per site
added to the cluster, that is, per unit increase in $L$, for a straight string in an
infinite nematic background, obtained by summing the changes in Rydberg interaction energy beyond nearest neighbours relative to the initial configuration. 

The remaining terms describe the string itself~\cite{Xu2026Interplay}. The spin sums run over neighbouring directional segments present in the string. The diagonal interaction $J_z$ distinguishes aligned neighbouring segments from kinks, while $J_{xy}$ exchanges adjacent opposite orientations and changes the string shape. These contributions originate from longer-range Rydberg interactions and ring-exchange processes, respectively. The subtraction of $1/4$ in the Ising term ensures that this term vanishes on a straight string.

Although expressed as a one-dimensional sequence of segments, the full string Hamiltonian describes spinon propagation in two spatial dimensions. The internal couplings can influence this propagation. Ferromagnetic $J_z>0$ penalizes kinks and favours straighter paths, while $J_{xy}$ rearranges the directional segments and thereby modifies subsequent endpoint hopping. Through their interplay with string growth and retraction, these terms can reshape the transverse spinon distribution even at a given cluster size, redistributing probability between the centre and the outer directions of the propagation cone.

In the effective description used here, we neglect the internal couplings $J_z$ and $J_{xy}$ and retain the endpoint hopping and the tension term $T L$. At cluster size $L$, there are $\lfloor L/2\rfloor$ directional segments, each admitting two orientations, giving $D_L=2^{\lfloor L/2\rfloor}$ allowed configurations. Here $\lfloor x\rfloor$ denotes the greatest integer not exceeding $x$. Uniform endpoint hopping and a potential depending only on $L$ leave invariant the subspace spanned by the normalized symmetric states
\begin{equation}
    \ket{L}
    =\frac{1}{\sqrt{D_L}}
      \sum_{\mathcal C_L}\ket{\mathcal C_L}.
    \label{eq:app_symmetric_length_state}
\end{equation}
Every odd-$L$ configuration has two forward continuations, whereas every even-$L$ configuration has one. Their coherent coupling produces alternating matrix elements $\sqrt{2}\Omega/2$ and $\Omega/2$. Over two extensions, every configuration has two descendants, giving the direct matrix element $-\sqrt{2}\frac{ (\Omega/2)^2}{V_0}$. The reduced Hamiltonian is therefore
\begin{align}
    H_{\mathrm{sp}}={}&
    \frac{\Omega}{2}\sum_{L\geq1}k_L
       \left(\ket{L+1}\bra{L}+\mathrm{H.c.}\right)
       \nonumber\\
    &-\sqrt{2} \frac{(\Omega/2)^2}{V_0} \sum_{L\geq1}
       \left(\ket{L+2}\bra{L}+\mathrm{H.c.}\right)
       \nonumber\\
    &+\sum_{L\geq1}TL\ket{L}\bra{L},
    \label{eq:app_symmetric_hamiltonian}
\end{align}
where $k_L=\sqrt{2}$ for odd $L$ and $k_L=1$ for even $L$.
This Hamiltonian describes a generalized Wannier--Stark problem on a semi-infinite chain, with alternating nearest-neighbour hopping, second-order next-nearest-neighbour hopping, and a linear potential $TL$ supplied by the string tension.

Starting from $\ket{1}$, the cluster-size distribution is
\begin{equation}
    P(L,t)
    =\left|\bra{L}e^{-iH_{\mathrm{sp}}t}\ket{1}\right|^2,
\end{equation}
where $t$ is the elapsed time after the quench. This is a continuous-time quantum walk in cluster-size space on a semi-infinite chain.

Finally, the symmetric states determine the transverse spreading. We measure the transverse spreading in units of one allowed transverse step in the effective theory space, that is, in units of the lattice constant $a$. Thus, $\delta x_{\rm sp}=\sum_i d_i$. At even $i$, $d_i=+1$ for
$\Uparrow$ and $d_i=-1$ for $\Downarrow$; at odd $i$, $d_i=0$. As a result,
\begin{align}
    \langle\delta x_{\rm sp}^2\rangle
    &=\langle (\sum_id_i)^2\rangle
    =\langle\sum_{i}d_i^2\rangle+\langle\sum_{i\neq j}d_i d_j\rangle \nonumber\\
    &=\langle \lfloor \frac{L}{2} \rfloor \rangle 
    \approx \frac{\langle L-1\rangle}{2}
\end{align}
At fixed $L$, the directional choices have equal weight, so the conditional distribution is binomial.

\renewcommand{\bibpreamble}{%
  \noindent\textsuperscript{*} These authors contributed equally to this work.\par
  \noindent\textsuperscript{\(\dagger\)} Corresponding authors:
  \href{mailto:ctsui@quantumsc.cn}{ctsui@quantumsc.cn},
  \href{mailto:chenf@quantumsc.cn}{chenf@quantumsc.cn},
  \href{mailto:wei_xu@iphy.ac.cn}{wei\_xu@iphy.ac.cn},
  \href{mailto:changyanwang@cqu.edu.cn}{changyanwang@cqu.edu.cn}.\par
}
\bibliography{references_tc}

\end{document}